\documentclass[letterpaper,twocolumn,10pt]{article}
\usepackage{usenix2019_v3}

\hypersetup{
    colorlinks=true,
    linkcolor=black,
    citecolor=black,
    urlcolor=black
}
\usepackage{tikz}
\usepackage{amsmath}
\usepackage{listings}
\usepackage{booktabs}

\begin{document}

\date{}

\title{\Large \bf Alcor: CPU-Assisted Hot-Expert Load Balancing for Distributed MoE Inference}


\author{
\begin{minipage}{6.82in}
\centering
\large
{\rm Tian Pan}$^{1,2,*}$, {\rm Xingxing Liu}$^{1,*}$, {\rm Ziyang Yang}$^{2}$, {\rm Jingliang Liu}$^{1}$, {\rm Yi Xie}$^{3}$\\
{\rm Bin Guo}$^{3}$, {\rm Zhongliang Zhou}$^{1}$, {\rm Mao Miao}$^{1}$, {\rm Hao Wang}$^{2}$, {\rm Yi Liu}$^{2}$\\
{\rm Mingfei Ma}$^{3}$, {\rm Yongzhan He}$^{1}$, {\rm Peilong Wang}$^{1}$, {\rm Zhenyu Hou}$^{1}$, {\rm Dou Shen}$^{1}$\\[0pt]
$^{1}$Baidu (China) Co., Ltd. \quad $^{2}$Beijing University of Posts and Telecommunications \quad $^{3}$Intel\\[2pt]
$^{1}$\{liuxingxing01, liujingliang, zhouzhongliang, miaomao01\}@baidu.com\\
\hspace*{1.2em}\{heyongzhan, wangpeilong01, houzhenyu, shendou\}@baidu.com\\
$^{2}$\{pan, yziyang, h.wang, liu\_yi\}@bupt.edu.cn\\[-3pt]
$^{3}$\{ethan.xie, tobin.guo, mingfei.ma\}@intel.com\\[-4pt]
{\footnotesize $^{*}$Equal contribution.}
\end{minipage}
}
\maketitle

\vspace{-0.1in}
\begin{abstract}


Mixture-of-Experts (MoE) inference under expert parallelism (EP) suffers from skewed routing: a few hot experts overload their hosting GPU ranks, causing them to become stragglers that delay each decoding step. Existing expert-parallel load balancing (EPLB) mitigates this imbalance by replicating hot experts, but replication can increase active expert groups and associated weight reads while consuming scarce HBM. We present \emph{Alcor}, a CPU-assisted hot-expert offloading system for EP MoE decoding. Alcor exploits underutilized CPU compute and host memory to absorb excess hot-expert work without changing GPU expert placement or adding HBM-resident expert weights. Before EP dispatch, it diverts selected token--expert branches to node-local CPUs, where they execute concurrently with the remaining GPU workload and bypass both EP all-to-all exchanges. Alcor combines a capacity-constrained fast-path scheduler with slow GPU-side EPLB, a shared-memory asynchronous handoff that preserves a single replayable GPU execution graph, and overlapped CPU-cache warmup that hides expert-weight loading from the critical path. We evaluate Alcor on up to 32 GPUs. With 1K-token inputs and outputs, it improves per-GPU throughput by 4.2--13.7\% across 8--32 GPUs. CPU offloading handles 5.77--8.89\% of routed branches while reducing the busiest rank's routed-branch load by 12.4--20.3\%.

\end{abstract}

\vspace{-0.2cm}

\vspace{-0.1in}

\section{Introduction}
\vspace{-0.1in}

Mixture-of-Experts (MoE) models scale model capacity by activating only a small subset of experts for each token \cite{shazeer2017outrageously,lepikhin2021gshard,fedus2022switch}. However, skewed routing concentrates tokens on a few hot experts. Under expert parallelism (EP), where experts are distributed across GPUs, their hosting ranks become stragglers, delaying the entire MoE layer at cross-rank synchronization. This imbalance is particularly costly for decoding, where delays caused by hot experts recur across hundreds or thousands of generated tokens. Modern serving systems increasingly separate prefill and decode, making decode-time efficiency critical to inference latency and throughput \cite{patel2024splitwise,zhong2024distserve}.

Existing systems primarily address expert imbalance through expert-parallel load balancing (EPLB), which replicates hot experts across GPU ranks \cite{deepseek2024v3,deepseek2025eplb}. However, balancing token counts does not necessarily improve decode throughput. In our DeepSeek-V4-Flash experiments on 16 GPU accelerators, EPLB with 32 replicas reduces target-rank max-to-mean load by 43\% (2.15 to 1.22), yet decreases aggregate throughput by 4.61\% and increases P99 TPOT by 8.92\%. This regression reflects two costs: more physical replicas increase active expert groups and associated weight reads (with 128 tokens, increasing active groups from 16 to 64 raises two-GEMM latency from 0.30 to 0.99 ms), while 32 and 128 replicas reduce available token capacity by 6.64\% and 27.36\%, respectively, due to HBM consumption. These limitations raise a natural question: \textit{Can we leverage underutilized CPUs in GPU servers to absorb excess computation from hot experts, rather than continuing to rely solely on GPU resources?} In our decode deployment, GPU utilization reaches approximately 73\%, while CPU utilization remains at only 2.3--2.4\% and roughly 90\% of host DRAM is available. Recent CPU extensions, such as Intel AMX, make CPU-side expert computation practical, offering an opportunity to turn idle host resources into an additional execution path.

We present \emph{Alcor}, a CPU-assisted hot-expert offloading system for EP MoE decoding. Alcor maintains full expert copies in host DRAM and dynamically assigns hot experts to node-local CPU virtual slots, without changing GPU expert placement or adding HBM-resident expert weights. Crucially, it diverts selected token--expert branches \textbf{before EP Dispatch}: these branches execute on the local CPU and bypass both EP all-to-all exchanges, while the remaining branches follow the original GPU path. CPU results are merged locally at the source rank after GPU Combine. Unlike whole-expert or request-level offloading, Alcor operates at token--expert branch granularity, preserving the router's decisions, routing weights, and expert computation. It thus reduces both expert computation and communication at overloaded GPU ranks.

The main challenge is that CPU expert MLPs are 15.7--59.9$\times$ slower than GPU execution for batch sizes of 8--256. Alcor exploits CPU--GPU concurrency instead: D2H transfer, CPU computation, and H2D transfer must fit within the GPU's remaining execution window. When this round trip is fully overlapped, CPU offloading reduces GPU critical-path work without extending the decoding step. This constraint motivates three design mechanisms.

\textbf{First, tracking changing hotspots under limited CPU capacity.} Multiple GPUs share a CPU, limiting concurrent expert execution, while hot experts continuously drift: consecutive forward passes have approximately 87\% Top-8 overlap, dropping to 45--50\% across 500 passes. Alcor introduces \textbf{two-timescale expert balancing}: slow GPU-side EPLB handles long-term placement, while a fast CPU-side scheduler dynamically assigns hot experts to node-level slots. The scheduler reconstructs complete expert demand by combining GPU-received and CPU-diverted traffic, selects the hottest experts within the aggregate CPU slot budget, and distributes them across nodes in round-robin order. Source ranks then divert matching branches subject to per-step token caps, bounding CPU execution within the available overlap window.

\textbf{Second, coordinating CPU and GPU without disrupting execution.} A host-driven handoff fragments replayable GPU execution graphs, increasing per-step p50 latency by 2.69--3.29$\times$ in our microbenchmarks. Alcor employs a \textbf{shared-memory asynchronous handoff}: GPU ranks write selected branches into preallocated buffers, publish requests, and continue executing the remaining GPU workload. A resident CPU worker processes these requests and writes back expert results, while graph-recorded D2H/H2D transfers and device-side dependencies preserve a single replayable execution graph. If CPU execution misses its reserved window, synchronous retrieval after Combine preserves correctness. The common coordination protocol is separated from platform-specific transfer and synchronization primitives through a lightweight adapter.


\textbf{Third, hiding CPU expert cold-start overhead.} A cold first GEMM takes 5.24--5.78 ms, 10--97$\times$ longer than warm execution. Alcor uses \textbf{overlapped CPU-cache warmup}: it reuses the fast scheduler's next-layer expert assignment to prefetch weights into CPU cache while the GPU processes preceding work. Prefetching is non-blocking, restricted to CPU idle windows, and immediately preempted by actual computation requests. Expert weights remain in host DRAM; only their cache residency is prepared.




We implement Alcor on an eight-node SuperPod with 32 accelerators and eight CPUs. Across 8-, 16-, and 32-GPU deployments, it improves per-GPU throughput by 4.2--13.7\% with 1K-token inputs and outputs. CPU execution handles 5.77--8.89\% of routed branches, yet reduces the busiest rank's load by 12.4--20.3\%, demonstrating the effectiveness of local CPU offloading in relieving overloaded ranks.

This paper makes the following contributions:
\vspace{-2mm}
\begin{itemize}
    \setlength{\itemsep}{1pt}
    \setlength{\parskip}{0pt}
    \setlength{\topsep}{1pt}
    \setlength{\parsep}{0pt}

    \item We introduce \emph{Alcor}, a CPU-assisted hot-expert offloading system that diverts selected token--expert branches to node-local CPUs before EP Dispatch, reducing both expert computation and all-to-all traffic without changing GPU expert placement.

    \item We design a two-timescale, capacity-constrained balancing mechanism that combines slow GPU-side EPLB with a fast CPU-side scheduler to track drifting hotspots, reconstruct complete expert demand, and bound offloading by CPU capacity and GPU overlap windows.

    \item We develop efficient heterogeneous execution through a shared-memory asynchronous handoff that preserves GPU graph replay and overlapped CPU-cache warmup, with a platform adapter decoupling coordination logic from accelerator-specific primitives.

    \item We implement and evaluate Alcor across multiple GPU deployment scales and workloads, demonstrating its effectiveness in improving throughput and reducing rank-level load imbalance.
\end{itemize}
\vspace{-2mm}

\vspace{-0.3cm}

\vspace{-0.1in}

\section{Background and Motivation}
\vspace{-0.1in}

\subsection{MoE Decode Characteristics}
\label{sec:moe-decode}
\vspace{-0.1in}

\begin{figure}[t]
  \centering
  \includegraphics[width=0.9\columnwidth]{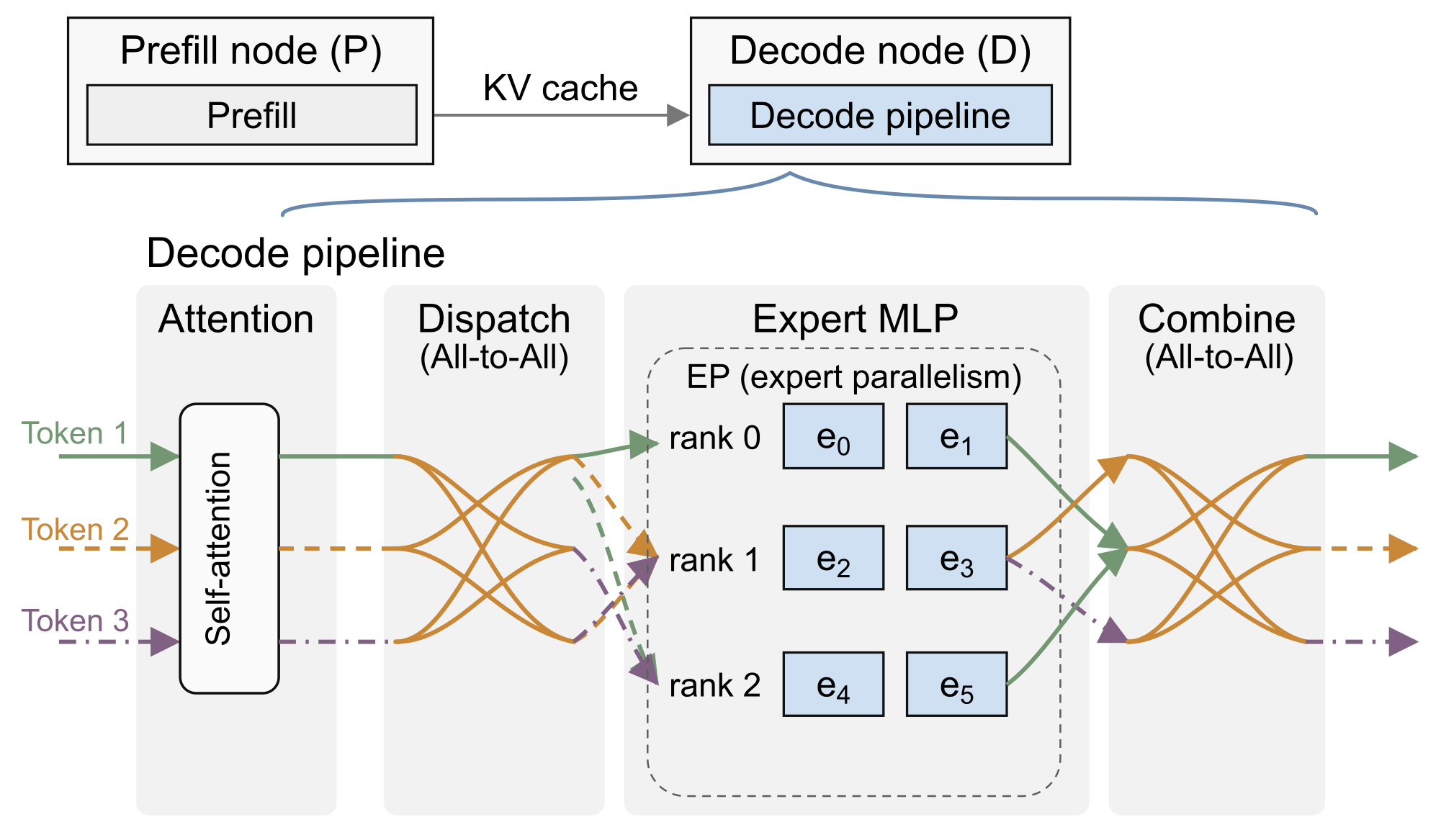}
  \caption{MoE inference and expert parallelism.}
  \vspace{-0.1in}

  \label{fig:moe-ep}
  \vspace{-0.1in}
\end{figure}

Mixture-of-Experts (MoE) models replace the dense feed-forward network (FFN) with multiple experts, of which only a small subset is activated for each token by a router. This sparse activation enables scaling model capacity without proportionally increasing per-token computation \cite{shazeer2017outrageously,lepikhin2021gshard,fedus2022switch}. In distributed inference, experts are partitioned across GPUs using expert parallelism (EP). Each MoE Transformer block consists of four stages: Attention, Dispatch, Expert MLP, and Combine. Dispatch uses an all-to-all exchange to route tokens to the ranks hosting their selected experts, while Combine returns the expert outputs to their originating ranks (Fig.~\ref{fig:moe-ep}).

Modern LLM serving systems adopt prefill-decode (PD) disaggregation, placing these phases on separate nodes to accommodate their distinct computational characteristics \cite{patel2024splitwise,zhong2024distserve}. Prefill processes many prompt tokens in a forward pass and is typically compute-bound. In contrast, decode generates output tokens autoregressively, processing one new token per request at each step, and is typically memory-bound by expert-weight reads. Consequently, decode operates with substantially smaller per-expert batches than prefill.

We quantify this difference using DeepSeek-V4-Flash, which contains 256 routed experts per layer and activates six routed experts per token \cite{deepseek2026v4flash}. Given a data-parallel degree $DP$, a batch size of $bs$ requests per DP replica, and an input length of $L$, the aggregate number of tokens routed to each expert across DP replicas is approximately:

\vspace{-0.2in}

\begin{equation}
\vspace{-0.2cm}
M_{\mathrm{prefill}} \approx
\frac{DP \cdot bs \cdot L \cdot 6}{256},
\qquad
M_{\mathrm{decode}} \approx
\frac{DP \cdot bs \cdot 6}{256}.
\vspace{-0.1cm}
\end{equation}

Thus, the per-expert token count in prefill is approximately $L$ times that in decode. With typical input lengths of 1K--4K tokens, prefill may deliver thousands of tokens to each expert, whereas decode typically delivers only tens.

\begin{figure}[t]
  \centering
  \includegraphics[width=0.8\columnwidth]{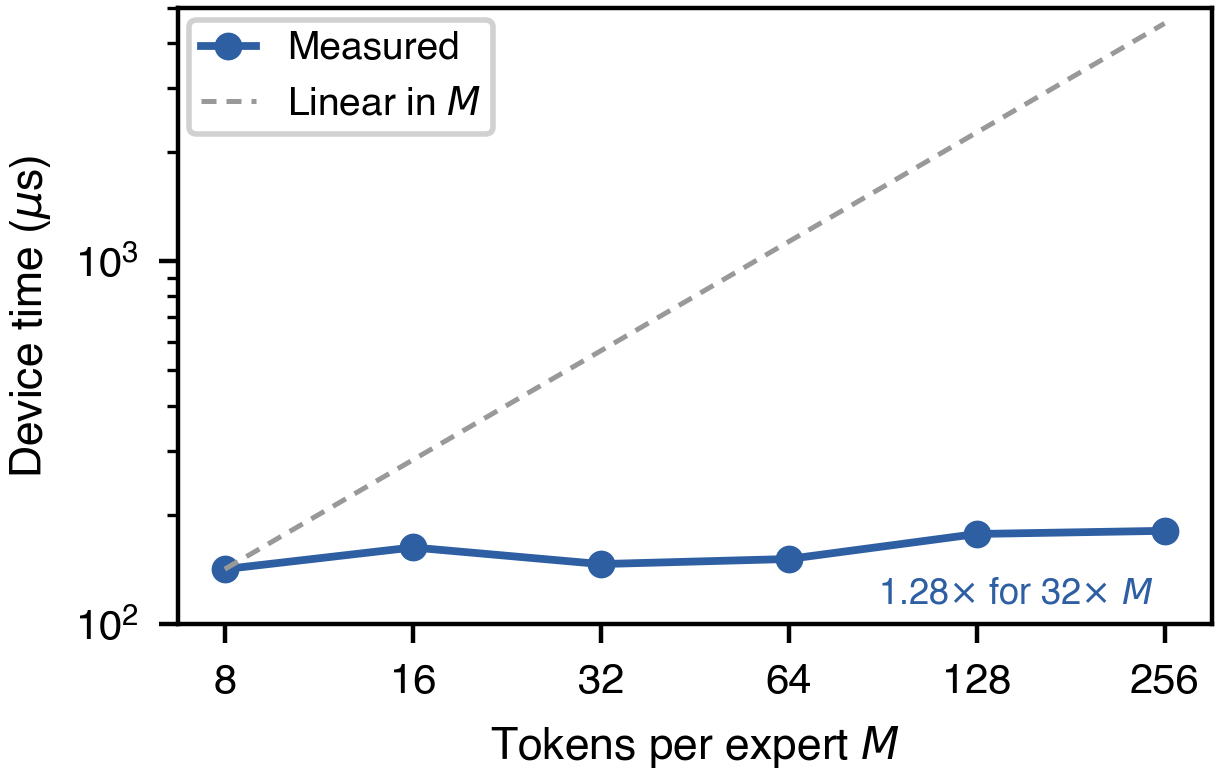}
  \vspace{-0.1in}
  \caption{Single-expert MLP device time versus token count $M$ on one GPU, using the production \texttt{moe\_apply} path ($H=4096$, $I=2048$, $E=1$, top-$k=1$). }
  \label{fig:expert-mlp}
  \vspace{-0.2in}
\end{figure}

Despite these small batches, expert MLP execution time exhibits weak scaling with token count in the decode regime. This is partly because expert weights are reused across input tokens, allowing their access cost to be amortized over a larger batch. Our measurements on an AI accelerator (XPUs) platform show that increasing the number of tokens per expert from 8 to 256 (32$\times$) increases device execution time only from 141.6 to 180.6~$\mu$s (1.28$\times$), as shown in Fig.~\ref{fig:expert-mlp}. This indicates that execution time does not scale proportionally with routed work, making token-count balance an imperfect proxy for decode-time computational balance.

\vspace{-0.15in}
\subsection{Characterizing Expert Load Imbalance}
\vspace{-0.1in}

Expert load imbalance manifests at two levels: expert computation and inter-rank communication. At the expert level, skewed routing causes a small subset of experts to receive substantially more tokens than others. At the rank level, GPUs hosting hot experts handle more routed branches during Dispatch and Combine. These two forms of imbalance are related but not equivalent: hot experts may be distributed across different ranks, partially balancing their aggregate workloads, or concentrated on a few ranks, amplifying rank-level imbalance.

\begin{figure}[t]
  \centering
  \includegraphics[width=0.92\columnwidth]{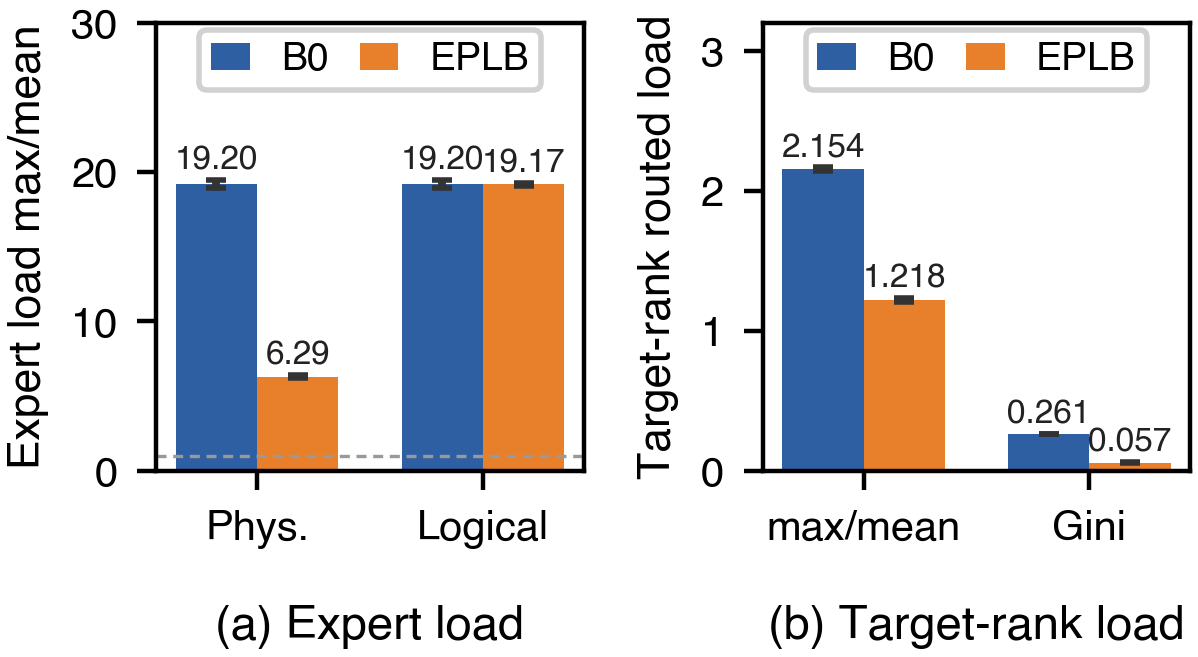}
  \vspace{-0.1in}
  \caption{Expert and target-rank load imbalance, and the effect of EPLB (DeepSeek-V4-Flash, 16-GPU EP; mean across 43 layers and three runs, with standard-deviation error bars). }
  \label{fig:load-imbalance}
  \vspace{-0.1in}
\end{figure}

We characterize both levels using DeepSeek-V4-Flash on a 16-GPU EP deployment. Without EPLB, the physical-expert max-to-mean load ratio reaches $19.20 \pm 0.27$ across 43 layers, with the eight hottest experts receiving 31.3\% of all routed tokens (Fig.~\ref{fig:load-imbalance}(a)). Enabling EPLB with 32 redundant replicas reduces the physical-expert ratio to 6.29, while the logical-expert ratio remains nearly unchanged at 19.17. This shows that replication redistributes workload across physical copies without changing the underlying routing skew. At the rank level, the target-rank routed-branch count has a max-to-mean ratio of $2.15 \pm 0.01$, with a Gini coefficient of 0.261. EPLB reduces these metrics to 1.22 and 0.057, respectively (Fig.~\ref{fig:load-imbalance}(b)). The different imbalance ratios at the expert and rank levels highlight why both dimensions must be considered when balancing distributed MoE workloads.

The impact of rank-level imbalance extends beyond the computation performed by hot ranks. Dispatch and Combine are cross-rank synchronization points, and an MoE layer completes only after all participating ranks finish. Consequently, ranks with lighter workloads must wait for overloaded ranks, with Combine exposing the completion-time skew after expert computation. Thus, imbalance increases not only the workload of hot ranks but also the synchronization waiting time experienced by other ranks, particularly around Combine.

\begin{figure}[t]
  \centering
  \includegraphics[width=0.8\columnwidth]{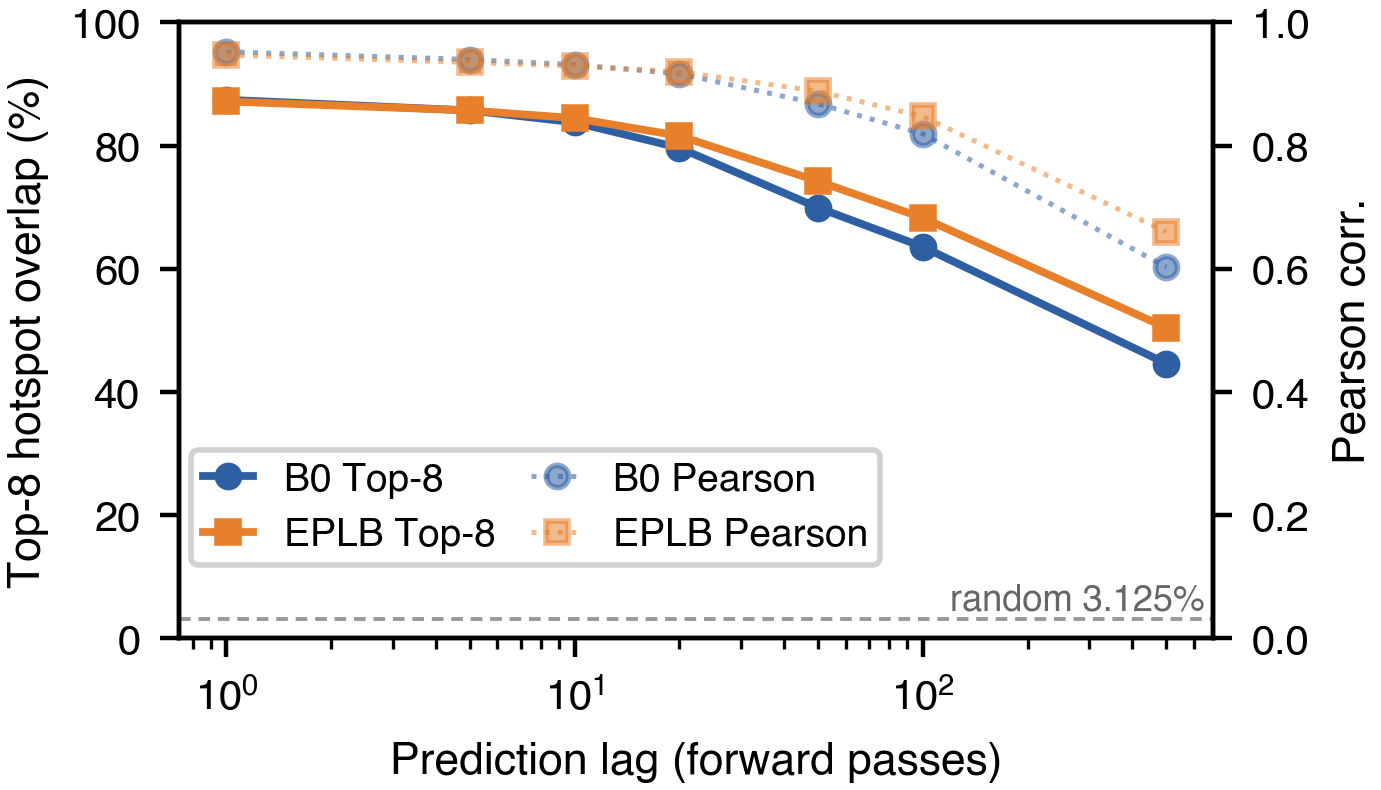}
 \vspace{-0.1in}

  \caption{Temporal locality of hot experts (DeepSeek-V4-Flash, 16-GPU EP, B0 and EPLB with $R = 32$, three runs). Curves track Top-8 overlap and Pearson correlation of same-layer logical-expert loads over forward-pass lags.}
  
  \label{fig:hot-expert-locality}
  \vspace{-0.2in}

\end{figure}

Hot experts exhibit short-term temporal locality despite long-term changes in hotspot identities. We measure the overlap between Top-8 hot-expert sets within the same layer across different forward-pass intervals (lags), together with the Pearson correlation of their load vectors (Fig.~\ref{fig:hot-expert-locality}). Consecutive forward passes (lag=1) retain approximately 87\% Top-8 overlap and a load correlation of 0.95. As the interval increases, overlap declines to 64--68\% at lag=100 and 45--50\% at lag=500, compared with a random baseline of only 3.125\% (8/256). Meanwhile, the median duration for which an individual expert remains continuously hot is only one forward pass, with a P99 of approximately 133--140 forward passes. These results reveal a combination of short-term predictability and long-term hotspot drift: recent expert activity provides useful information for near-future decisions, but fixed expert assignments become increasingly stale over time. This motivates fine-grained online load adaptation while also creating opportunities to prefetch expert weights before their next use.

\vspace{-0.15in}
\subsection{Limitations of GPU-Side Load Balancing}
\vspace{-0.1in}

Existing approaches to expert load imbalance primarily operate on the GPU side and fall into three categories. Router-side balancing modifies routing during training to encourage more uniform expert utilization. Traditional methods use auxiliary losses, which may interfere with model optimization \cite{fedus2022switch}, while loss-free balancing dynamically adjusts expert biases \cite{auxiliarylossfree2024}. However, both approaches cannot directly respond to hotspots that emerge and drift during inference. Another line of work optimizes MoE execution through communication and kernel optimizations, such as fusing all-to-all exchanges \cite{deepseek2024v3}. These techniques reduce execution overhead but leave the underlying expert-load distribution unchanged. The most widely adopted inference-time approach is expert-parallel load balancing (EPLB), which creates redundant copies of hot logical experts and places them across GPU ranks to distribute their workloads \cite{deepseek2024v3,deepseek2025eplb}. DeepSeek EPLB supports both hierarchical placement (across nodes and then within each node) and global placement across ranks.

Despite improving token-count balance, EPLB does not necessarily improve decode performance. The fundamental issue is that balancing token counts is not equivalent to minimizing critical-path execution time. As discussed in \S\ref{sec:moe-decode}, decode is memory-bound, making expert-weight accesses a major component of execution cost. Distributing tokens of a logical expert across more physical replicas can increase the number of distinct physical expert groups activated within a decode batch, requiring the GPU to access more expert weights and potentially increasing Expert MLP latency even when the input-token count remains unchanged.

\begin{figure}[t]
  \centering
  \includegraphics[width=0.75\columnwidth]{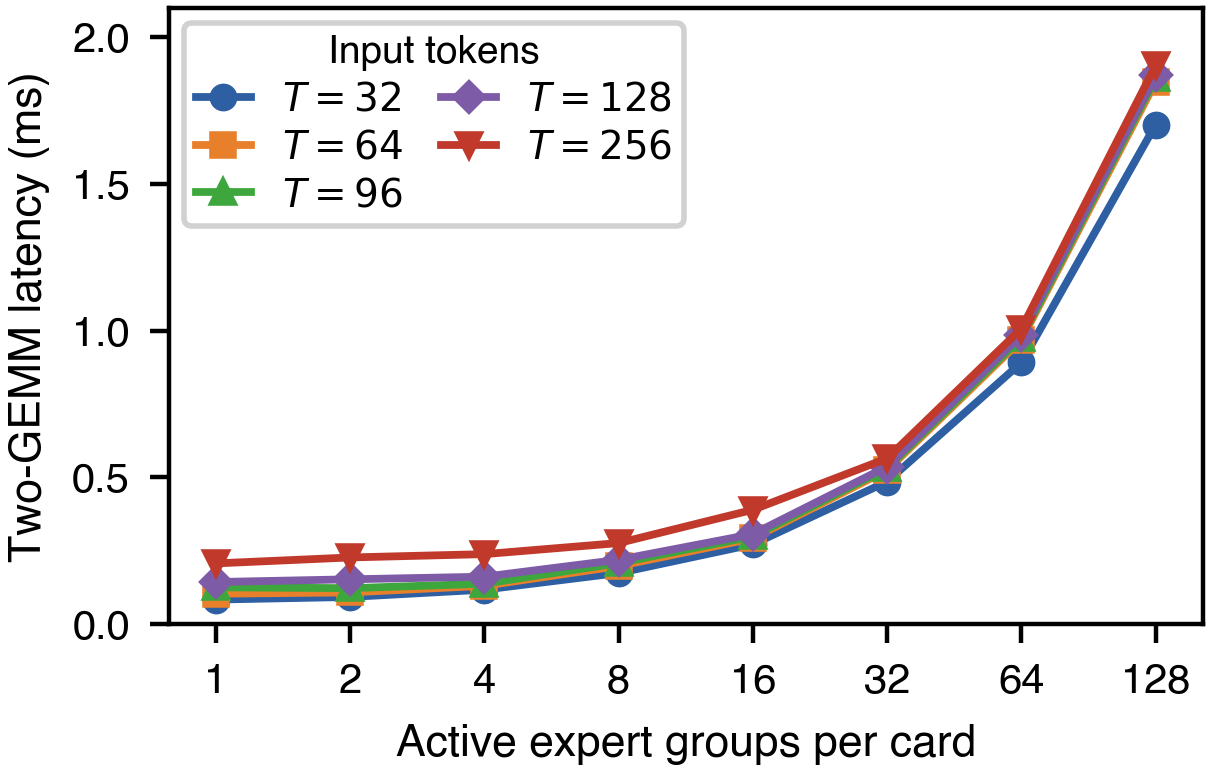}
  \vspace{-0.1cm}
  \caption{Single-card expert GEMM latency versus the number of active expert groups at fixed input-token counts. Each curve fixes the input size $T$ (32, 64, 96, 128, or 256). The x-axis shows active expert groups on one card, and the y-axis reports the median combined latency of the two GEMMs.}
  \label{fig:active-expert-groups}
  \vspace{-0.3cm}
\end{figure}

We isolate this effect through single-GPU expert GEMM measurements. With 128 input tokens fixed, increasing the number of active expert groups from 16 to 32 and 64 raises the median combined latency of the two expert GEMMs from approximately 0.30 to 0.54 and 0.99 ms, respectively (Fig.~\ref{fig:active-expert-groups}). The same trend appears across other tested input sizes. This demonstrates that active expert-group count affects execution time independently of token count, consistent with findings that balancing activated experts differs from balancing tokens in memory-bound MoE serving \cite{yu2025activatedexperts}. Together with weak single-expert MLP scaling (\S\ref{sec:moe-decode}), this explains why token-count balance may not shorten the decode critical path.

Redundant replicas also consume HBM, competing with KV cache and other inference data for GPU memory. In our 16-GPU deployment, compared with R=0, replica counts of R=32 and R=128 reduce available token capacity by 6.64\% and 27.36\%, respectively. Moreover, EPLB relies on periodic expert relocation because moving GPU-resident weights is expensive. In our deployment, rebalancing occurs approximately every 1,000 forward passes, while Top-8 hotspot overlap has already declined to 45--50\% at lag=500. Thus, expert placement can become stale before the next rebalancing operation. Consistent with this limitation, the vLLM-Ascend deployment guide cautions that EPLB may reduce performance when decode load falls below 128 tokens per die \cite{vllmascend_eplb}.

These limitations expose three gaps in GPU-side load balancing: token-count balance may not reflect actual decode execution cost, redundant replicas consume scarce HBM, and periodic placement updates cannot closely track transient hotspots. Rather than adding more GPU-resident replicas, we explore leveraging underutilized CPUs to dynamically absorb excess hot-expert computation without changing GPU expert placement or consuming additional HBM.

\vspace{-0.15in}

\subsection{Underutilized CPU Resources}
\vspace{-0.1in}

GPU-side solutions are constrained by scarce HBM resources. Redundant expert replicas and larger inference batches compete for GPU memory, limiting concurrent token processing. Could underutilized host resources provide an alternative? Our measurements reveal substantial unused CPU compute and memory resources in decode nodes.

On the storage side, GPU HBM is nearly saturated by model weights, KV cache, and activations, whereas host DRAM offers substantially more capacity and remains largely unused. On the compute side, CPUs primarily handle scheduling and data movement during decode, leaving much of their computational capacity idle. At our 16-GPU operating point, GPU utilization reaches approximately 73\%, while CPU utilization is only 2.3--2.4\%. Each node has four accelerators and approximately 755 GiB of host memory across three NUMA domains, of which 686--699 GiB (roughly 90\%) remains available. Meanwhile, each accelerator consumes approximately 86.5--87 GiB of HBM. This resource imbalance suggests that host memory can accommodate a full copy of expert weights, while idle CPUs offer additional compute capacity.

However, available CPU resources alone do not guarantee practical expert offloading, as conventional CPUs have historically been much slower than GPUs for dense matrix operations. Recent CPU matrix extensions, particularly Intel Advanced Matrix Extensions (AMX), introduce dedicated two-dimensional tile hardware for matrix computation. Independent measurements on Intel Sapphire Rapids report approximately 2--4$\times$ speedups over AVX-512 for many matrix-intensive workloads, while Intel reports gains of up to 8.6$\times$ for selected operations \cite{intel_amx,larabel2023amx}. These advances enable idle CPUs to execute expert MLPs alongside GPUs.

\vspace{-0.1in}

\subsection{Prior CPU--GPU Offloading Approaches}
\vspace{-0.1in}

Existing CPU--GPU offloading systems target different bottlenecks in MoE inference. One category uses CPUs for expert computation, primarily addressing model-capacity constraints or throughput on single-GPU and single-node deployments~\cite{fiddler2025,craft2026,ktransformers2025,moelightning2025,lia2025,coxmoe2026,trimoe2026}. Another uses host memory to store expert weights, fetching them to GPUs for execution when needed, without utilizing CPU compute for expert MLPs~\cite{moeinfinity2024,towardmoe2024}. A third offloads other inference operations to CPUs, including attention, EP communication, and request-level decode~\cite{fastdecode2024,uep2026,chorus2026}.
Despite these efforts, CPU-assisted expert computation for mitigating dynamic expert-load imbalance in multi-GPU EP inference remains unexplored. Alcor addresses this gap by using node-local CPUs to execute excess hot-expert branches.

\vspace{-0.1in}

\section{Alcor Architecture}
\vspace{-0.1in}

\subsection{Design Rationale}
\label{sec:design-rationale}
\vspace{-0.1in}

\begin{figure}[t]
\centering
\includegraphics[width=\columnwidth]{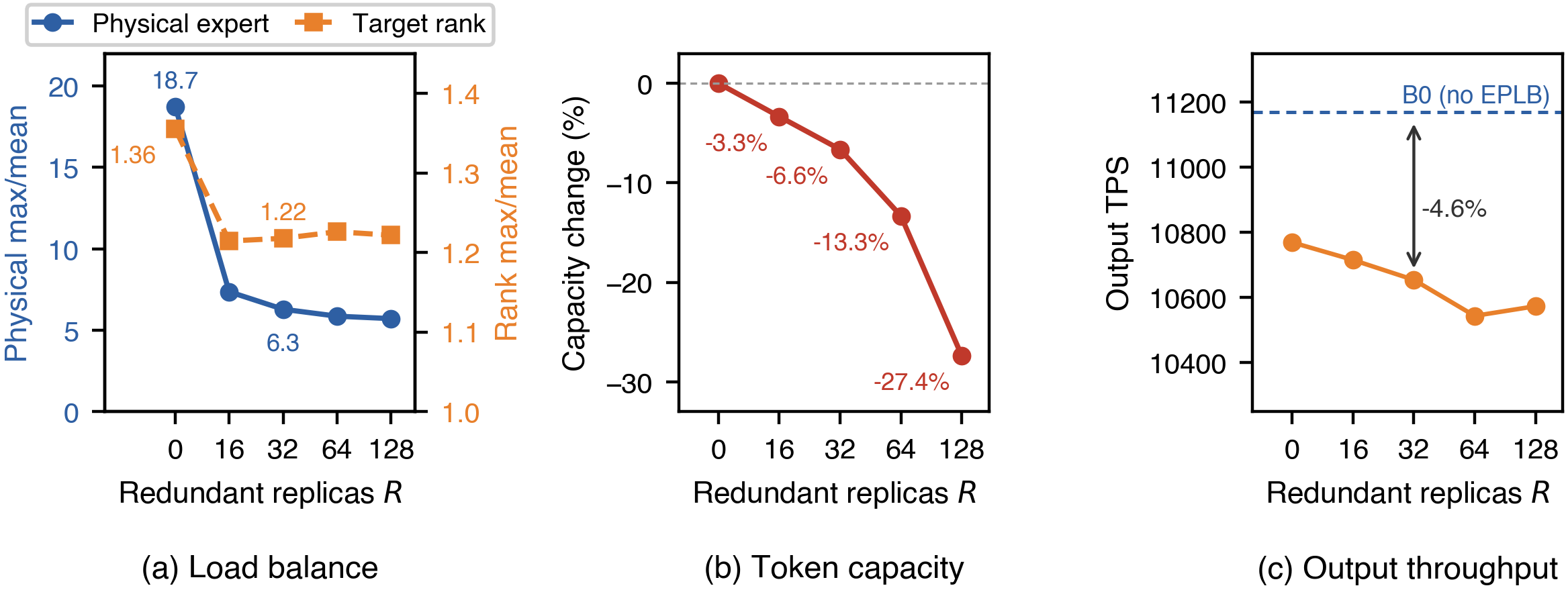}
\vspace{-0.2in}
\caption{EPLB replica-count sweep on 16-GPU EP during the post-rebalance measurement window. (a) Physical-expert and target-rank max-to-mean (separate axes); (b) token capacity relative to $R=0$; (c) aggregate output TPS and the B0 (no EPLB) reference, shown as a dashed line.}
\label{fig:replica-sweep}
\vspace{-0.2in}
\end{figure}

EPLB measurements motivate a shift from replica-based load balancing to critical-path optimization. We sweep the replica count $R \in \{0,16,32,64,128\}$ on our 16-GPU deployment to examine the benefits of additional GPU replicas (Fig.~\ref{fig:replica-sweep}). Although replication reduces physical-expert imbalance, its marginal benefit quickly diminishes: $R=32$ achieves 96.7\% of the imbalance reduction obtained at $R=64$, while doubling replicas to 64 yields only the remaining 3.3\%. At the rank level, max-to-mean remains between 1.21 and 1.23 for $R \geq 16$, indicating limited further improvement. Meanwhile, HBM costs continue to grow: relative to $R=0$, available token capacity decreases by 3.34\%, 6.64\%, 13.32\%, and 27.36\% at $R=16,32,64,$ and $128$, respectively. Aggregate TPS decreases by approximately 2.1\% across $R=0$--64, with all replica configurations remaining below the no-replication baseline. These results show that further GPU replication incurs increasing memory costs without corresponding throughput gains. The optimization target should therefore be reducing the critical-path workload of the slowest GPU rank, rather than minimizing the load-imbalance ratio.

We therefore explore using underutilized CPUs to absorb excess hot-expert computation instead of creating more GPU-resident replicas. Alcor maintains full expert-weight copies in host DRAM and dynamically assigns hot logical experts to node-local CPU virtual slots. Before EP Dispatch, source ranks divert matching token--expert branches to local CPUs, subject to a per-step token cap, while remaining branches follow the original GPU path. CPU execution overlaps with the remaining GPU workload, and its results return to the source rank for local merging after GPU Combine. This source-side diversion allows CPU-handled branches to bypass both EP all-to-all exchanges, reducing GPU expert computation and peak-rank communication without changing GPU expert placement or adding HBM-resident expert weights.

The key feasibility condition is that the entire CPU round trip must fit within the remaining GPU execution window:

\begin{equation}
T_{\mathrm{D2H}} + T_{\mathrm{CPU\text{-}MLP}} +
T_{\mathrm{H2D}}
\leq T_{\mathrm{GPU\text{-}remaining}}.
\end{equation}

The CPU round trip includes input transfer from GPU to CPU (D2H), expert computation, and result transfer back to GPU (H2D). The overlap window is determined by the GPU work remaining after offloaded branches are removed. If the round trip exceeds this window, the uncovered portion delays the final merge and extends the decode critical path. We define the overlap ratio as $\eta = T_{\mathrm{CPU\text{-}roundtrip}}/T_{\mathrm{GPU\text{-}remaining}}$; CPU execution is fully hidden when $\eta \leq 1$. Recent CPU matrix extensions, particularly AMX, make such overlap possible. This constraint necessitates capacity-constrained offloading: only enough hot-expert work should be diverted to keep the CPU round trip within the available GPU execution window.

\vspace{-0.1in}
\subsection{System Overview}
\vspace{-0.1in}

\noindent\textbf{Overall Architecture.}
Alcor consists of three components: a GPU data plane, a CPU execution layer, and a control plane. The GPU data plane retains the original EP execution path, while node-local CPUs provide an additional execution path for selected hot-expert branches. The control plane periodically monitors expert and rank loads, selects hot experts within CPU capacity, and publishes node-level CPU slot tables. Its decisions are decoupled from per-step GPU execution and take effect in subsequent iterations.

\noindent\textbf{Data-plane Execution.}
After Attention and routing, each source rank consults its node's CPU slot table before EP Dispatch. Matching token--expert branches are diverted to the local CPU, subject to a per-step token cap, while the remaining branches follow the original GPU path through Dispatch, Expert MLP, and Combine. CPU-bound activations and routing metadata are transferred to host memory through D2H, where the corresponding CPU experts execute the MLP. Their results are transferred back through H2D and merged locally at the source rank after GPU Combine. The two paths execute concurrently: the GPU processes the remaining branches while the CPU handles offloaded work, with CPU result retrieval overlapping the GPU execution path.

\noindent\textbf{Out-of-band Control Plane.}
The control plane operates independently of the per-step data path. A recorder collects per-rank and per-expert traffic statistics, which are aggregated across ranks using All-Reduce and then consolidated by logical expert. Based on this global load view, the fast balancer selects hot experts within the aggregate CPU slot budget and distributes them across nodes. It publishes the resulting per-layer, per-node assignments through CPU slot tables, which participating source ranks consult before Dispatch. The control loop updates these assignments periodically rather than requiring fresh coordination during each layer's execution.

\begin{figure*}[t]
\centering
\includegraphics[width=0.71\textwidth]{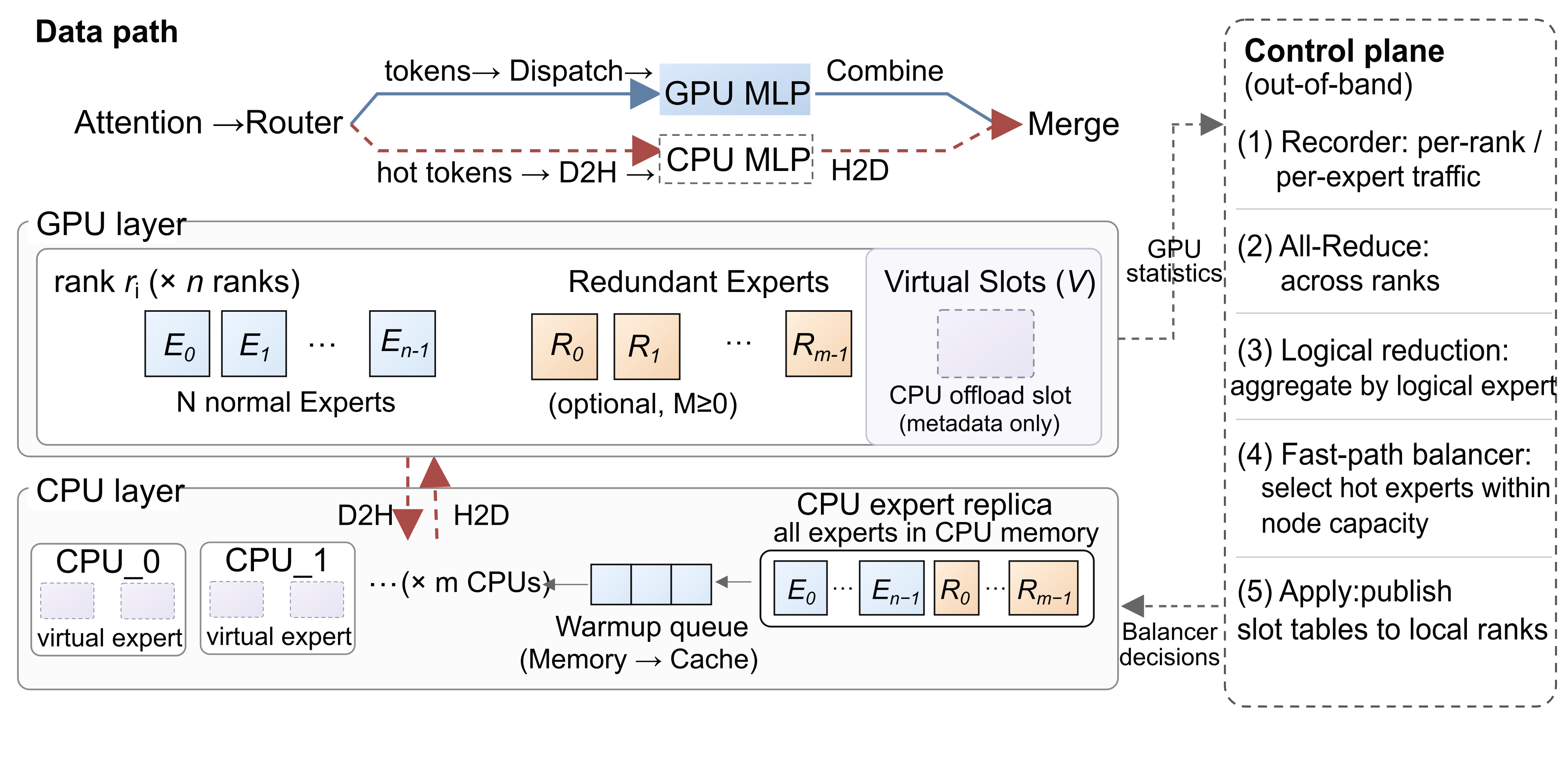}
\vspace{-0.1in}
\caption{System overview of Alcor.}
\label{fig:overview}
\vspace{-0.18in}
\end{figure*}

\noindent\textbf{Expert Representation and Offloading Granularity.}
Alcor maintains three representations of an expert. A logical expert is the model-level routing target. Its physical replicas reside in GPU HBM, including the original placement and additional copies maintained by EPLB. Its CPU virtual replica is represented by a metadata-only slot on the GPU, while the full expert weights reside in host DRAM. Unlike static CPU placement, Alcor maintains copies of all experts in host memory, allowing any logical expert to become eligible for CPU execution as hotspots change. Each virtual slot identifies one logical expert at a time, but offloading occurs at token--expert branch granularity: only branches matching the slot assignment and admitted by the per-step cap are diverted, while all others remain on the GPU. The CPU fast path thus complements, rather than replaces, GPU-side EPLB.

\noindent\textbf{Communication and Semantic Preservation.}
Source-side diversion reduces communication as well as GPU computation. Let $n_{s,t}$ denote the number of token--expert branches routed from source rank $s$ to target rank $t$ in one decode step, and $d_{s,t}$ the subset diverted to the source rank's local CPU before Dispatch. Since offloaded branches bypass both EP all-to-all exchanges and their results are merged locally, the total branch volume in each exchange decreases by the global offload fraction:
\begin{equation}
\vspace{-0.1in}
\rho =
\frac{\sum_{s,t} d_{s,t}}
     {\sum_{s,t} n_{s,t}}.
     \vspace{-0.in}
\end{equation}
This reduction is concentrated on ranks hosting hot experts, whose relative communication reduction can exceed $\rho$. As Dispatch and Combine are synchronization points, reducing traffic at these peak-load ranks helps relieve the same critical path as reducing their expert computation. Importantly, offloading does not change the router's expert selections or routing weights. CPU and GPU execute the same logical expert functions, and CPU results are merged with GPU outputs at their original token positions. Alcor therefore changes where expert computation executes without changing the original routing or expert-computation semantics.

\vspace{-0.1in}
\subsection{Technical Challenges}
\vspace{-0.1in}

\label{sec:design-challenges}

\noindent\textbf{Challenge 1: Limited CPU Capacity.}
Multiple GPUs share a node's CPU resources, but only a finite number of CPU cores or dies can execute expert MLPs concurrently. Consequently, the number of simultaneous hot experts can exceed the node's CPU admission capacity. The available capacity is further constrained by the overlap window established in \S\ref{sec:design-rationale}: even when CPU resources are available, admitting too many token--expert branches can extend the CPU round trip beyond the remaining GPU execution window. This limitation is substantial in practice. For batch sizes of 8--256 tokens per expert, CPU MLP execution takes 2.22--10.82~ms, approximately 15.7--59.9$\times$ the corresponding GPU execution time of 141.6--180.6~$\mu$s. Moreover, the set of source ranks submitting CPU work need not correspond one-to-one with the available CPU dies. Thus, the system must determine both which hot experts to assign to node-level CPU slots and how many branches to admit from each source rank, while respecting CPU capacity and the overlap constraint.

\vspace{-0.01in}

\noindent\textbf{Challenge 2: Preserving GPU Graph Replay.}
Inference systems use GPU execution graphs to capture a decode step's kernel sequence and replay it with a single host submission, avoiding repeated kernel-launch overhead. CPU offloading introduces two cross-device handoffs: submitting selected branches before Dispatch and retrieving results for merging after Combine. A host-driven implementation synchronizes at each handoff and launches subsequent GPU work separately, fragmenting the execution graph and forfeiting its batched-launch benefits. Our microbenchmarks isolate this overhead using a fixed workload of 24 GPU kernels per iteration. Breaking whole-graph replay increases per-step p50 latency by 2.69--3.29$\times$ across payload sizes of 1--128, even without CPU expert computation. Each additional host boundary incurs approximately 10\% marginal overhead, while naive rendezvous introduces two additional device kernels per boundary. The challenge is therefore to coordinate asynchronous CPU execution and bidirectional data transfers without fragmenting GPU graph replay or introducing host-side synchronization into the critical path.

\begin{figure}[t]
\centering
\includegraphics[width=0.9\columnwidth]{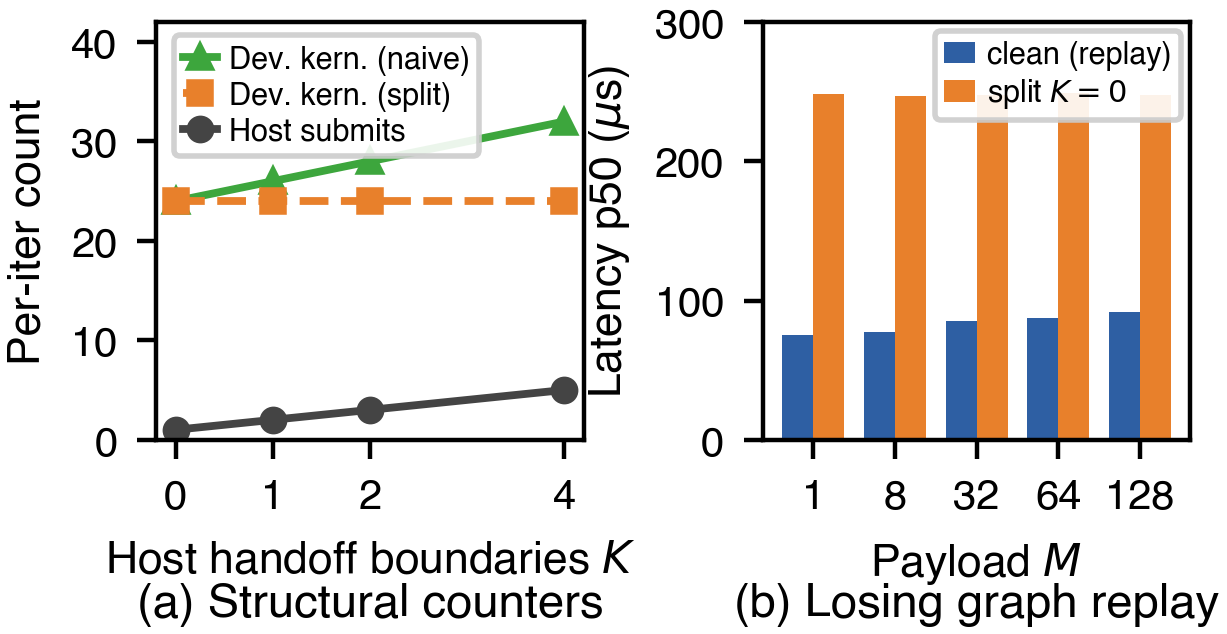}
\vspace{-0.1in}
\caption{Microbenchmark of host-driven handoff overhead. (a) Structural overhead as host handoff boundaries increase. (b) GPU replay latency across different payload sizes.}
\label{fig:graphcost}
\vspace{-0.1in}
\end{figure}

\noindent\textbf{Challenge 3: CPU Expert Cold-Start Overhead.}
Although expert weights reside in host DRAM, executing an expert requires bringing its weights into the CPU cache. A cold first GEMM takes 5.24--5.78~ms, compared with 54--640~$\mu$s when the weights are cache-resident, a 10--97$\times$ difference. Measurements using the production CPUInfer/forwardExperts path show that cold-start latency varies by only approximately 10\% across payload sizes, whereas warm execution time increases with computation size. This indicates that loading weights into cache, rather than matrix computation itself, dominates cold-start overhead. Since hot experts are selected dynamically, loading their weights only when an actual request arrives would introduce substantial delays into the CPU execution path. The challenge is to prepare expert weights in the CPU cache ahead of demand without adding synchronization or competing with actual CPU computation.
\begin{figure}[t]
\centering
\includegraphics[width=0.8\columnwidth]{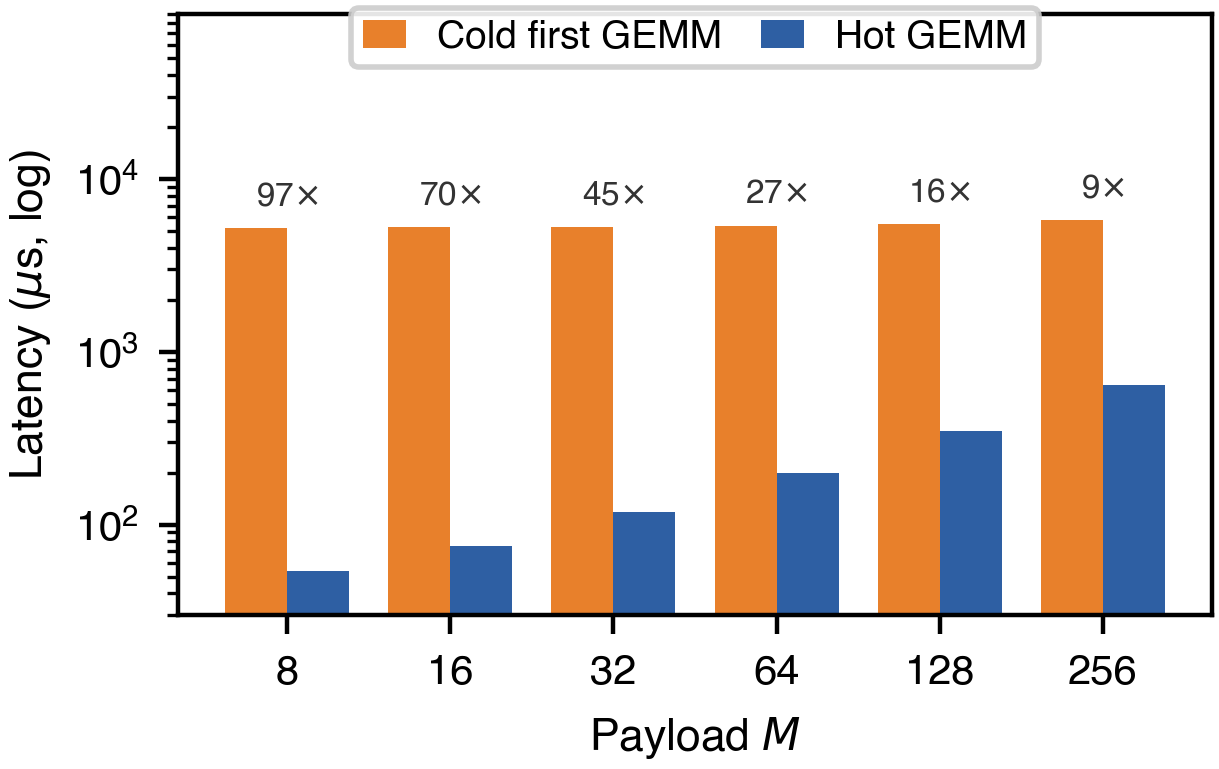}
\vspace{-0.12in}
\caption{CPU expert GEMM latency under cold-cache and warm-cache after cache eviction, with different payload sizes.}
\label{fig:warmupcost}
\vspace{-0.23in}

\end{figure}

\vspace{-0.1in}
\section{System Implementation}
\label{sec:implem}
\vspace{-0.1in}

\subsection{Two-Timescale Expert Balancing}
\label{sec:fastpath}
\vspace{-0.1in}

\noindent\textbf{Coordinating Slow and Fast Balancing Paths.}
Alcor combines existing GPU-side EPLB with a new CPU fast path to address expert imbalance at different timescales. The slow path periodically adjusts GPU replicas to correct long-term placement skew. Since it requires expert-weight migration and consumes HBM, it runs infrequently (approximately every 1,000 forward passes). In contrast, the fast path dynamically assigns hot logical experts to node-local CPU slots by updating a small metadata table without moving GPU-resident weights. It can therefore refresh every configured $K$ forward passes, tracking sub-second hotspot drift.

\begin{figure}[t]
\centering
\includegraphics[width=0.8\columnwidth]{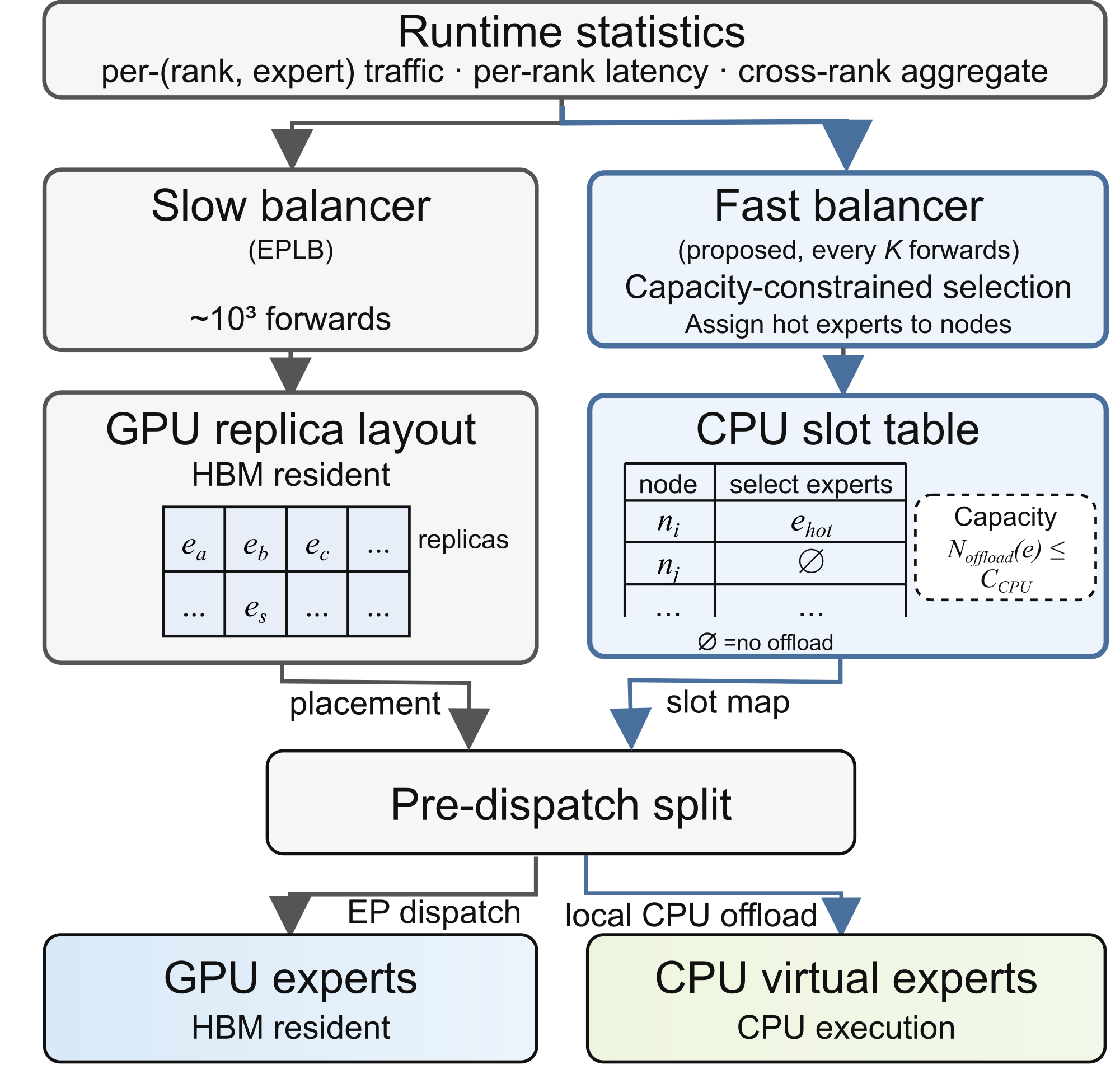}
\vspace{-0.12in}
\caption{Overview of Alcor's two-timescale expert balancing, showing the interaction between GPU-side EPLB and the CPU fast path at the pre-Dispatch split.}
\label{fig:fastslow}
\vspace{-0.2in}
\end{figure}

The two paths make independent decisions and converge at the runtime dispatcher before EP Dispatch. The slow path determines GPU physical-expert placement, while the fast path determines which logical experts each node's CPU can serve. Source ranks consult the CPU slot assignments to divert matching branches; all others follow the original GPU path. Thus, EPLB addresses long-term placement skew, while CPU offloading absorbs transient hotspots without changing GPU placement. Fig.~\ref{fig:fastslow} illustrates their interaction.

\noindent\textbf{Reconstructing Complete Expert Demand.}
The fast balancer must identify hot experts based on their actual demand, including CPU-diverted branches. However, the GPU-side recorder only observes branches reaching GPU Dispatch. Since CPU-bound branches are removed from the routing assignments before Dispatch, GPU-received traffic alone underestimates the demand of offloaded experts.

Alcor maintains two counters for each MoE layer: $recv[L,p]$, which records tokens received by GPU physical expert $p$, and $mask[L,e]$, which records token--expert branches diverted to CPUs for logical expert $e$. The scheduler reconstructs complete logical-expert demand as:

\vspace{-0.1in}
\begin{equation}
\begin{aligned}
load ={}& \operatorname{ToLogical}
          (\operatorname{AllReduce}(recv))\\
       &+ \operatorname{AllReduce}(mask).
\end{aligned}
\label{eq:demand-reconstruction}
\end{equation}

\vspace{-0.1in}
Here, $\operatorname{ToLogical}$ aggregates traffic across physical replicas of the same logical expert. The resulting load includes both GPU- and CPU-handled branches and provides a globally consistent demand view across ranks.

This reconstruction prevents feedback oscillation between offloading and expert selection. Without adding back $mask$, an offloaded expert would appear less popular in the next measurement window and might be removed from the CPU slot table. Its traffic would then return to GPUs, making it hot again. Adding $mask$ reconstructs demand independently of previous offloading decisions, ensuring that the scheduler tracks routing changes rather than artifacts of its own actions.

\noindent\textbf{Capacity-Constrained Hot-Expert Assignment.}
Using reconstructed demand, the fast balancer selects CPU-eligible experts within the aggregate slot budget. Let $S$ denote CPU expert slots per node and $N$ the number of nodes. For each layer, the scheduler selects the top $S \cdot N$ logical experts by demand and distributes them across nodes in round-robin order. Specifically, node $n$ receives entries $n,n+N,n+2N,\ldots$, up to $S$ experts, where $n$ is a zero-based node index.

This policy exploits the fact that a node's CPU can intercept only branches originating from its local ranks. Under our deployment's traffic distribution, each node observes roughly $1/N$ of a logical expert's total traffic. Assigning the same top $S$ experts to every node would duplicate slot assignments, whereas distributing the global top-$SN$ list covers more distinct hot experts under the same aggregate slot budget.

The slot table is organized by layer and node, with each slot identifying one logical expert. All participating ranks within a node derive the same assignment because the scheduling inputs are globally aggregated and the assignment rule contains no rank-specific terms. This consistency ensures that all source ranks agree on which experts their local CPU can serve. The scheduler publishes updated assignments in place to a persistent device buffer, making them visible before the next GPU graph replay. Since updates modify only slot metadata without migrating weights, the fast path can refresh more frequently than EPLB. A logical expert remains eligible even when GPU replicas exist within the same node; the slot table determines which matching branches are diverted locally.

\noindent\textbf{Per-Step Branch Admission.}
The CPU slot table determines which experts are eligible for CPU execution, while each source rank independently determines how many branches to offload at each decode step based on live routing hits and its configured admission limit.

Let $h_{L,e}$ denote the number of tokens routed to expert $e$ by a source rank in layer $L$, and $\mathcal{M}_L$ the set of experts assigned to that node's CPU slots. The candidate branch count is:
\begin{equation}
D_L = \sum_{e\in\mathcal{M}_L} h_{L,e}.
\label{eq:candidate-branches}
\vspace{-0.1in}
\end{equation}
Candidates include all top-$k$ entries whose expert IDs match the slot table. Alcor neither samples candidates nor applies a proportional split; candidate volume follows actual routing. Under uniform routing, the expected candidate count is approximately $S\,bs\,k/E$, where $bs$ is the per-rank batch size, $k$ is the number of experts activated per token, and $E$ is the number of routed experts per layer. Since slots target hot experts, actual candidate counts can exceed this baseline.

Candidates are filtered by per-step capacity using two modes. With a row-position cap $C$, only matching branches from the first $C$ batch rows are admitted. This compile-time-constant gate is safe for GPU graph replay. Alternatively, with a per-expert budget $B$, each CPU expert admits at most $B$ tokens per layer per step. If $G$ ranks share a CPU, each rank admits up to $B/G$ matching branches in arrival order.

Admission preserves expert selection and slot assignments. Branches exceeding the limit retain their original GPU routing. Thus, every token--expert branch is computed exactly once: admitted branches run on the CPU, while all others remain on the GPU. At deployment, CPU compute resources, per-node expert slots, and per-step token caps are configured separately; the number of source ranks submitting CPU work need not correspond one-to-one to available CPU dies. Together, these constraints bound CPU execution by available capacity and the overlap window in \S\ref{sec:design-rationale}. If CPU execution misses this window, the runtime falls back to synchronous result retrieval after GPU Combine to preserve correctness. Algorithm~\ref{alg:fast-balancing} summarizes the scheduling and admission procedure.
\begingroup
\renewcommand{\lstlistingname}{Algorithm}
\begin{lstlisting}[
  caption={Fast-path Scheduling and Branch Admission.},
  label={alg:fast-balancing},
  basicstyle=\ttfamily\footnotesize,
  columns=fullflexible,
  keepspaces=true,
  breaklines=true,
  breakatwhitespace=true,
  breakautoindent=true,
  breakindent=1em
]
Procedure FastLoopTick():                    # every K forward passes
  recv, mask = PeekAndReset(recorder)         # per-window GPU and CPU counts
  load = ToLogical(AllReduce(recv)) + AllReduce(mask)
  for each layer L:
    hot = TopK(load[L], S * N)                # logical experts, descending demand
    for each node n in [0, N):
      slot[L,n] = [hot[j] for j in range(n, S * N, N)][:S]
    PublishInPlace(L, slot[L,*])              # visible to the next graph replay

Procedure PreDispatchCut(L, topk_ids, topk_weights):
  hit          = (topk_ids in mine[L])
  sel          = Admit(hit)                   # row cap C or per-expert budget B/G
  cpu_branches = Compress(topk_ids, topk_weights, sel)
  gpu_topk     = topk_ids.masked_fill(sel, -1)
  return cpu_branches, gpu_topk
\end{lstlisting}
\endgroup

\vspace{-0.1in}

\subsection{Asynchronous CPU--GPU Handoff}
\vspace{-0.1in}

\label{sec:async-handoff}

\noindent\textbf{Graph-Preserving Asynchronous Execution.}
CPU offloading introduces two GPU--CPU handoffs: submitting selected token--expert branches before Dispatch and retrieving their results for merging after GPU Combine. A straightforward implementation synchronizes with the host at each handoff and relaunches the subsequent GPU graph segment. This fragments the captured CUDA Graph, forfeiting batched-launch savings and reintroducing host-side launch overhead. Alcor instead decouples CPU task execution from GPU graph submission: GPU-side handoff operations are recorded in a single replayable graph, while a resident CPU process executes expert computation concurrently with the remaining GPU workload. CPU results are retrieved during GPU execution and merged locally at the source rank after Combine.

\noindent\textbf{Shared-Memory Request and Result Exchange.}
The GPU rank process and resident CPU process communicate through shared request metadata and preallocated input and output buffers. A monotonically increasing request sequence, \texttt{req\_seq}, identifies new work, while a corresponding completion sequence, \texttt{done\_seq}, indicates that CPU processing is complete. To avoid false sharing, these fields reside on separate cache lines. The CPU worker continuously polls \texttt{req\_seq}, while the GPU does not spin-wait on \texttt{done\_seq}.

\begin{figure}[t]
\centering
\includegraphics[width=\columnwidth]{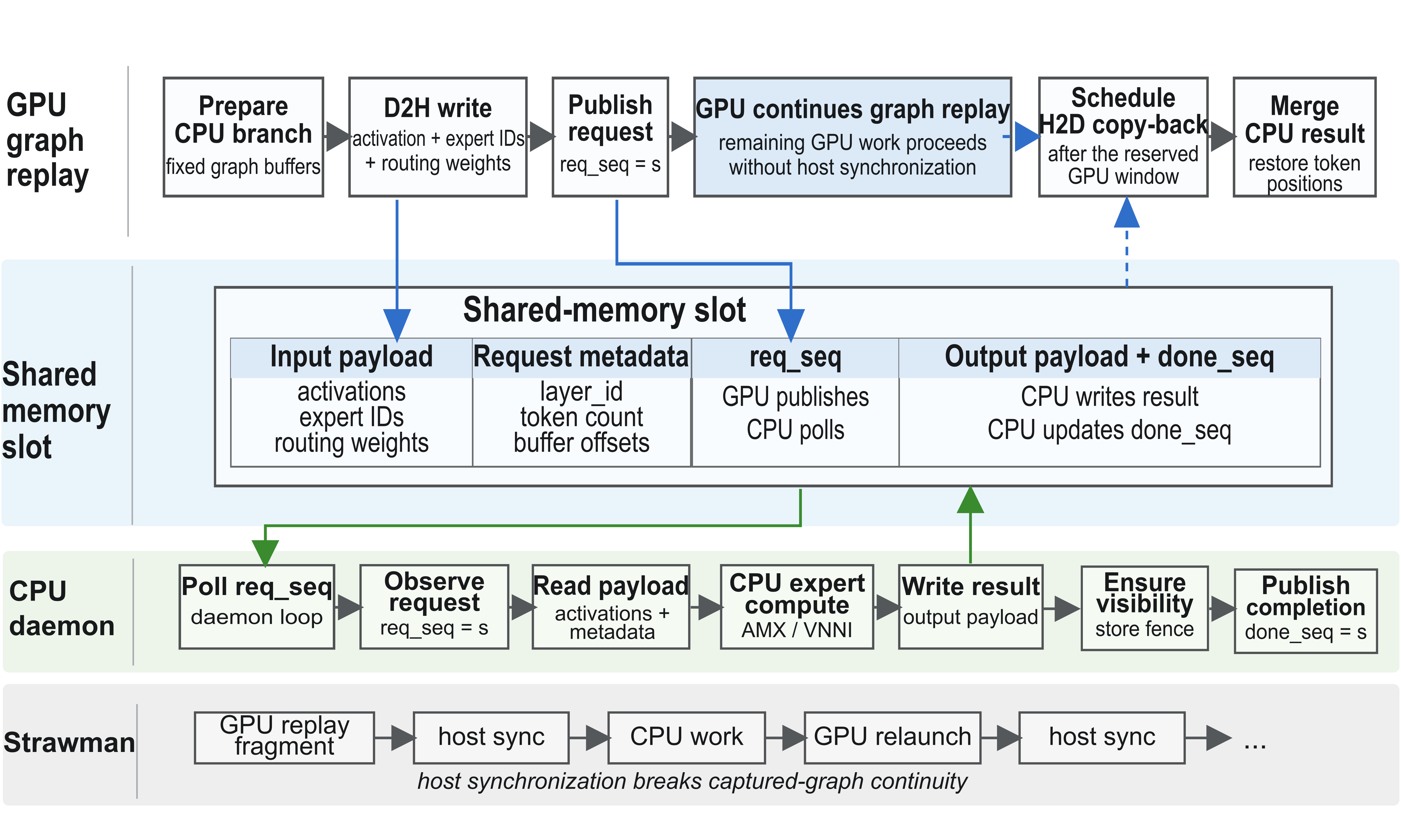}
\vspace{-0.1in}
\caption{Shared-memory asynchronous CPU–GPU handoff within a single GPU graph replay, contrasted with a host-synchronized strawman.}
\label{fig:handoff}
\vspace{-0.2in}
\end{figure}

A handoff proceeds as follows (Fig.~\ref{fig:handoff}). First, before EP Dispatch, a GPU side stream transfers selected activations, expert IDs, routing weights, and request metadata into the shared buffers via D2H. The GPU ensures payload visibility before publishing the next \texttt{req\_seq}, preventing the CPU from observing incomplete input. Second, the CPU worker detects the new sequence, reads the payload, and executes the expert MLP using the original routing weights. Meanwhile, the GPU processes the remaining branches through Dispatch, GPU Expert MLP, and Combine. Third, the CPU writes weighted expert outputs into the shared output buffer, ensures their visibility, and advances \texttt{done\_seq}. Finally, the GPU graph schedules H2D retrieval after the reserved GPU-work window. This transfer overlaps GPU Combine, after which the source rank restores original token positions and merges CPU contributions with GPU outputs.

Algorithm~\ref{alg:handoff} summarizes the GPU--CPU handoff protocol, including request publication, asynchronous CPU execution, result delivery, and local merging.

\vspace{-0.1in}
\begingroup
\renewcommand{\lstlistingname}{Algorithm}
\begin{lstlisting}[
  caption={Asynchronous CPU–GPU Handoff.},
  label={alg:handoff},
  basicstyle=\ttfamily\footnotesize,
  columns=fullflexible,
  keepspaces=true,
  breaklines=true,
  breakatwhitespace=true,
  breakautoindent=true,
  breakindent=1em
]
# GPU graph: after Router, before Dispatch
cpu_branches, gpu_topk = SplitBySlotsAndCapacity(topk)
fork side_submit:
  D2H(payload <- activations, cpu_branches, metadata)
  ensure_visible(payload)       # publish data before request
  publish_next(req_seq)

# GPU path and CPU worker execute concurrently
gpu_output = ExpertMLP(Dispatch(activations, gpu_topk))

# After the reserved GPU expert-work window; overlaps Combine
fork side_return:
  H2D(cpu_output <- result)     # CPU must have finished

gpu_output = Combine(gpu_output)
join side_return               # device-side dependency, not a CPU wait
output = MergeAfterCombine(gpu_output, cpu_output, token_positions)

# Resident CPU worker
last_seen = current_request_sequence
while true:
  s = wait_for_new_request(req_seq, last_seen)
  read payload
  result = WeightedExpertMLP(payload)
  ensure_visible(result)
  done_seq = s
  last_seen = s
\end{lstlisting}
\endgroup

\noindent\textbf{Preserving Graph Replay and Portability.}
Input transfers, request publication, result retrieval, and device-side stream dependencies are recorded in the same GPU graph. CPU participation therefore requires neither host-side graph segmentation nor additional graph launches at either handoff. Since CUDA Graph replay requires stable memory addresses, token and result buffers, request metadata, and sequence fields are preallocated and reused across iterations.

The protocol relies on graph-recorded asynchronous transfers, stream dependencies, and memory-visibility guarantees for shared buffers. A lightweight platform-specific adapter provides these capabilities, separating common coordination logic from accelerator-specific primitives. Thus, the protocol does not depend on vendor-specific polling instructions or cache-bypass mechanisms.

\noindent\textbf{Completion and Correctness.}
In the normal no-wait path, the GPU does not wait for \texttt{done\_seq} before scheduling result retrieval. Instead, CPU execution must finish within the reserved GPU-work window so that H2D retrieves valid results while GPU Combine proceeds. Importantly, a device-side stream join orders GPU operations and ensures transfer completion, but does not guarantee CPU completion. CPU admission must therefore be bounded by the available overlap window, making the per-step token cap in \S\ref{sec:fastpath} an execution requirement rather than merely a load-balancing preference.

If CPU execution misses this window, the runtime retrieves results synchronously after GPU Combine and before local merging. This fallback exposes the overrun on the decode critical path but prevents consumption of incomplete CPU results, preserving correctness without host synchronization in the normal path. Together, admission control and synchronous fallback ensure correct execution even when CPU computation exceeds its expected overlap window.

\vspace{-0.1in}

\subsection{Overlapped CPU-Cache Warmup}
\label{sec:warmup}
\vspace{-0.1in}

\noindent\textbf{Reusing Fast Balancer Assignments.}
Although Alcor keeps expert weights in host DRAM, executing an expert for the first time can incur CPU-cache loading overhead. The key challenge is determining which experts to prepare before their requests arrive. Rather than introducing a separate hotspot prediction mechanism, Alcor reuses the CPU expert assignments maintained by the fast balancer. The balancer determines which logical experts each node's CPU serves at the cross-forward timescale, while the prefetcher prepares their weights within the interval between successive layers. This design exploits the short-term temporal locality of hot experts: consecutive forward passes exhibit approximately 87\% Top-8 overlap for the same layer, with overlap remaining at 64--68\% at a lag of 100. Importantly, this locality is within the same layer across forwards, not across different layers. Measurements show that correlations between equally numbered experts across layers are close to the random baseline. Therefore, Alcor maintains a separate CPU expert assignment for each layer and consults the next layer's assignment, rather than assuming that an expert hot in layer $L$ will also be hot in layer $L+1$ or running an independent prediction algorithm.

\noindent\textbf{Overlapping Prefetch with GPU Execution.}
Based on these assignments, Alcor prepares the next layer's CPU expert weights while the GPU processes preceding work. When the GPU issues an expert-computation request for layer $L$, it simultaneously sends a fire-and-forget hint identifying the CPU expert assigned to layer $L+1$. After completing the current expert computation, the CPU uses its idle window to stream the next expert's weights from host DRAM into its cache. Meanwhile, the GPU proceeds with the attention computation for layer $L+1$. If prefetching completes before the next expert request arrives, the CPU can execute that expert using cache-resident weights, avoiding cold-start loading overhead. Thus, weight preparation overlaps with GPU execution without adding additional synchronization into the inference path.

\noindent\textbf{Keeping Prefetch Off the Critical Path.}
Alcor employs three mechanisms to ensure that prefetching does not interfere with actual expert execution. First, prefetch hints use a signaling channel independent of normal computation requests, and the GPU never waits for their completion. A missed or dropped hint simply falls back to cold loading when the actual request arrives. Second, prefetching runs only during the CPU idle window between the preceding layer's expert computation and the next request. An actual computation request immediately preempts ongoing prefetching. Since prefetching only reads expert-weight bytes into cache and performs no computation, it can be safely interrupted. Third, prefetching starts near the end of the available idle window rather than as early as possible, reducing the time during which prepared weights might be evicted before use.

Unlike approaches that prefetch expert weights from host memory into GPU memory~\cite{harmoeny,moeinfinity2024}, Alcor changes only CPU cache residency. Expert weights remain in host DRAM, and prefetching consumes neither additional GPU memory nor GPU--CPU interconnect bandwidth. A successful prefetch avoids cold loading; a missed, preempted, or invalidated prefetch falls back to the cold-load path. Separating expert assignment from cache preparation also isolates their failure modes: an inaccurate assignment affects load balancing, whereas an unsuccessful prefetch affects cache readiness.

\vspace{-0.2in}

\section{Evaluation}
\vspace{-0.15in}

\label{sec:evaluation}

We evaluate Alcor from three perspectives: end-to-end inference performance, its effectiveness in reducing GPU rank-level load imbalance, and its CPU, host-memory, and GPU resource overheads. We conduct experiments across 8-, 16-, and 32-GPU deployments. Unless otherwise specified, we compare OFF (CPU offloading disabled) against Ours, which enables the complete system, including GPU-side EPLB, the CPU fast path, and the execution optimizations in \S\ref{sec:implem}.

\vspace{-0.2in}
\subsection{Experimental Setup}
\label{sec:eval-setup}
\vspace{-0.1in}

We implement Alcor on an AI accelerator (XPUs) platform (the specific accelerator model is withheld in the submission version for double-blind review). Our evaluation cluster consists of eight nodes, each equipped with four accelerators and one Intel Xeon 6971P-C CPU with three NUMA domains and AMX support, for a total of 32 accelerators and eight CPUs. Each CPU serves the four accelerators in its node. We use DeepSeek-V4-Flash, which contains 43 layers and 256 logical routed experts per layer, activates top-$k=6$ experts per token, and employs EAGLE speculative decoding~\cite{deepseek2026v4flash}. AI coding agents are used sparingly for core system development but extensively for canary testing.

We use two deployment configurations for experiments. The 16-GPU deployment consists of four nodes with EP=16, a concurrency of 768, 1,024 input tokens, and 256 output tokens. It is used for expert-load characterization, CPU resource measurements, the EPLB replica sweep, and system-overhead measurements. End-to-end performance is evaluated at 32, 16, and 8 GPUs using eight, four, and two nodes, respectively.

Each CPU serves four GPUs. We configure an experts-per-CPU (EPC) limit to bound the number of simultaneous expert assignments admitted to each CPU. The load-effectiveness experiments use EPC=2. EPC is a software admission limit; the number of eligible source ranks need not correspond one-to-one to available CPU dies.

We report per-GPU tokens per second (TPS) and time per output token (TPOT) for end-to-end experiments, while the 16-GPU EPLB comparisons report aggregate TPS. We characterize load imbalance using rank-level max-to-mean imbalance (\texttt{imb}), the token--expert branch count on the busiest rank (\texttt{max\_rank}), and the fraction of routed branches handled by CPU (\texttt{div\_frac}). Throughput and load measurements are collected separately: throughput runs disable statistics and profiling, whereas load probes enable rank-level counters.

\vspace{-0.19in}
\subsection{End-to-End Performance}
\label{sec:e2e}

\vspace{-0.1in}

\begin{figure}[t]
\centering
\includegraphics[width=\columnwidth]{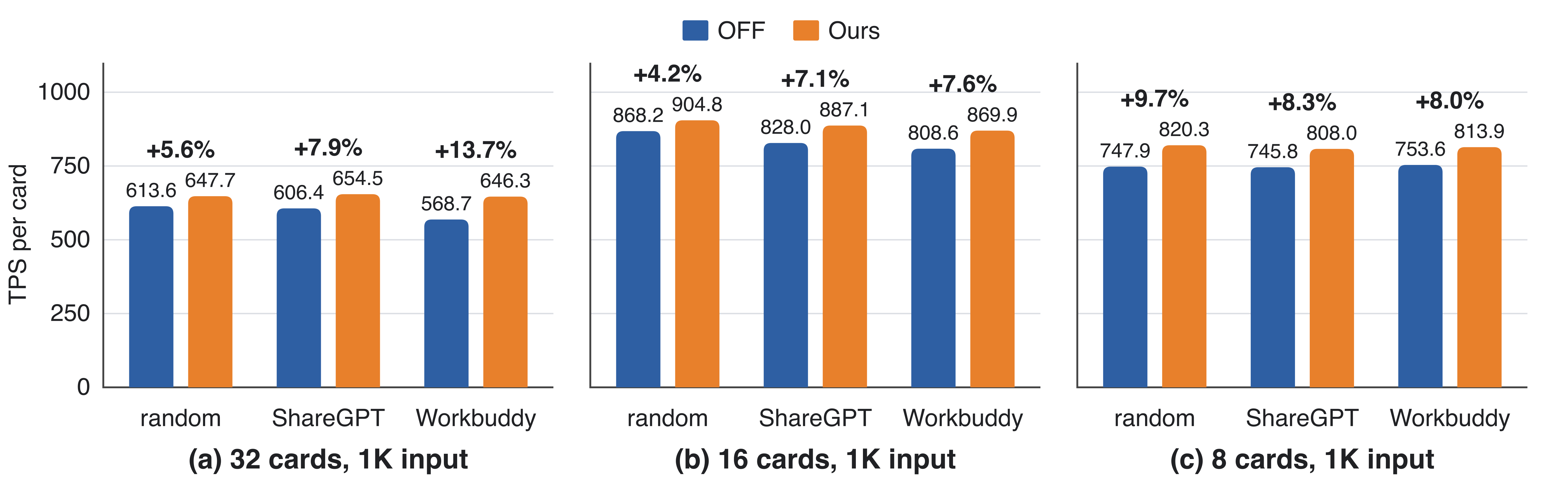}
\vspace{-0.2in}

\caption{Per-GPU decode throughput for (a) 32 GPUs, (b) 16 GPUs, (c) 8 GPUs. All workloads use 1K-token inputs and outputs. Labels above bars show the Ours-over-OFF gain.}
\label{fig:e2e}
\vspace{-0.2in}

\end{figure}

We compare OFF and Ours on three workloads: random, ShareGPT, and Workbuddy. All evaluated operating points generate 1,024 output tokens. Figure~\ref{fig:e2e} presents per-GPU decode throughput across three configurations:32 GPUs, 16 GPUs, and 8 GPUs, all with 1K-token inputs.

\noindent\textbf{32-GPU Deployment.}
This configuration uses eight nodes, a per-GPU batch size of 48, and an aggregate concurrency of 1,536. Both input and output lengths are 1,024 tokens. Ours uses EPC=2 and a per-step token cap of 16, with gather-GEMM and prefork enabled. Two independent six-round starts per configuration yield 12 samples per workload.

\noindent\textbf{16-GPU Deployment.}
This configuration uses four nodes, a per-GPU batch size of 48, and an aggregate concurrency of 768, with 1,024-token inputs and outputs. Ours uses EPC=1 and a per-step token cap of 16. To reduce temporal bias, runs follow the order OFF, Ours, Ours, OFF. We average rounds 3--5 across the two five-round segments per configuration.

\noindent\textbf{8-GPU Deployment.}
This configuration uses two nodes and a per-GPU batch size of 24. For 1K-token inputs, aggregate concurrency is 192, EPC=1, and the per-step token cap is 8. For 1K-token inputs, we report the palindrome-ordered mean of OFF and Ours across all three datasets.

At 1K-token inputs and outputs, Alcor improves per-GPU throughput across all three deployment scales and workloads. In the order random, ShareGPT, and Workbuddy, throughput increases by 5.6\%, 7.9\%, and 13.7\% at 32 GPUs; 4.2\%, 7.1\%, and 7.6\% at 16 GPUs; and 9.7\%, 8.3\%, and 8.0\% at 8 GPUs. At 16 GPUs, median TPOT remains stable, changing by only -1.1\% to +0.6\% relative to OFF. At 8 GPUs, mean TPOT decreases from 30.52--30.91~ms to 28.94--29.28~ms across the three workloads.

\vspace{-0.2in}

\subsection{Effectiveness Analysis}
\label{sec:effectiveness}
\vspace{-0.1in}

\begin{figure}[t]
\centering
\includegraphics[width=\columnwidth]{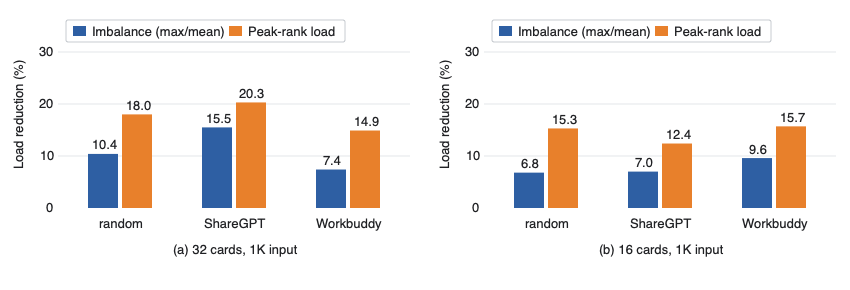}
\vspace{-0.2in}
\caption{Relative reductions in rank-level max-to-mean imbalance and busiest-rank branch count after CPU offloading. (a) 32 GPUs; (b) 16 GPUs.}
\label{fig:effectiveness}
\vspace{-0.2in}
\end{figure}

We next examine how CPU offloading redistributes routed branches across GPU ranks. For each run and measurement window, we count the branches assigned to each rank before source-side offloading and those remaining after subtracting CPU-handled branches. Figure~\ref{fig:effectiveness} reports the relative reductions in rank-level max-to-mean imbalance (\texttt{imb}) and busiest-rank branch count (\texttt{max\_rank}). We also report \texttt{div\_frac}, the fraction of all routed branches handled by CPU.

The 32-GPU probe uses configuration D (EPC=2 and a per-step token cap of 16) and records one sample every ten scheduling steps. The 16-GPU probe also uses EPC=2; random, ShareGPT, and Workbuddy contribute 9, 12, and 10 saturated measurement windows, respectively. Note that the 16-GPU end-to-end throughput experiment uses EPC=1.

At 32 GPUs, \texttt{imb} decreases by 10.4\%, 15.5\%, and 7.4\% on random, ShareGPT, and Workbuddy, respectively. The busiest-rank branch count decreases by 18.0\%, 20.3\%, and 14.9\%. For example, on ShareGPT, \texttt{imb} falls from 2.537 to 2.144, while the busiest-rank count decreases from 13,817 to 11,012. At 16 GPUs, \texttt{imb} decreases by 6.8\%, 7.0\%, and 9.6\%, while the busiest-rank branch count decreases by 15.3\%, 12.4\%, and 15.7\%, respectively.

CPU execution handles 5.77--8.37\% of routed branches at 32 GPUs and 5.84--8.89\% at 16 GPUs. Across both scales, busiest-rank load reductions are about two to four times the global offload fraction. This demonstrates that Alcor preferentially absorbs excess traffic from heavily loaded ranks rather than uniformly distributing CPU work. The reduction in max-to-mean imbalance is smaller than that in busiest-rank load because offloading also reduces the mean rank load.

\vspace{-0.2in}
\subsection{System Overhead}
\vspace{-0.1in}

\label{sec:system-overhead}

We evaluate the resource costs of CPU offloading on the 16-GPU deployment by comparing three configurations: B0 (no EPLB replicas), B1 (EPLB with $R=32$), and Ours (CPU offloading enabled with the same EPLB configuration as B1). CPU and host-memory measurements are obtained from paired offload-disabled and offload-enabled snapshots on the same hardware using identical measurement utilities. B0 and B1 do not run a CPU expert worker, whereas Ours runs a resident \texttt{cpu\_expertd} process.

As shown in Table~\ref{tab:resources}, HBM usage remains approximately 86.5--87.0~GiB per GPU across all three configurations. Ours matches B1 because full CPU-side expert copies reside in host DRAM and introduce no additional HBM consumption beyond the existing EPLB replicas.

CPU utilization increases from 2.2\% at baseline to 34\% with offloading enabled. The \texttt{cpu\_expertd} process consumes about 66 logical cores, corresponding to 34\% of the node's 192 logical cores and roughly two NUMA offload domains. Host-memory usage increases from approximately 50~GiB to 310~GiB, a net increase of about 260~GiB for the full expert copy. Despite this increase, approximately 439~GiB (58\%) of host memory remains available.

These results show the resource trade-off of Alcor. The CPU fast path consumes additional host compute and DRAM capacity but does not require further HBM-resident expert weights. In contrast, GPU-side EPLB with $R=32$ reduces available token capacity by 6.64\% in our 16-GPU replica sweep (\S\ref{sec:design-rationale}). Alcor shifts the cost of additional expert capacity from scarce GPU memory to underutilized host resources, while preserving the GPU expert placement.

\begin{table}[t]
\vspace{-0.1in}

\centering
\caption{Resource usage on one node in 16-GPU deployment.}
\label{tab:resources}
\footnotesize
\setlength{\tabcolsep}{3.5pt}
\begin{tabular}{@{}lrrr@{}}
\toprule
Metric & B0 & B1 ($R=32$) & Ours \\
\midrule
HBM per GPU (GiB) & 86.5--87.0 & 86.5--87.0 & 86.5--87.0 \\
CPU utilization & $\sim$2.2\% & $\sim$2.2\% & $\sim$34\% \\
Host memory used & $\sim$50 GiB & similar to B0 & $\sim$310 GiB \\
\bottomrule
\end{tabular}
\vspace{-0.2in}

\end{table}

\vspace{-0.15in}

\section{Discussion}
\vspace{-0.12in}

\label{sec:discussion}

\noindent\textbf{CPU Capacity and Resource Constraints.}
CPU offloading introduces resource constraints beyond GPU HBM. In our deployment, each CPU serves four GPUs, and the number of source ranks submitting CPU work need not match the number of available CPU dies. Thus, CPU execution is bounded by compute capacity, expert slots, and per-step token limits. Admitted work must also fit within the GPU execution window to avoid extending the decode critical path.

\noindent\textbf{Interconnect and Host-Memory Constraints.}
Offloading shifts resource demand from GPU HBM to the GPU--CPU interconnect and host DRAM. Each branch requires D2H activation transfer and H2D result retrieval, making interconnect bandwidth a potential bottleneck at high offload rates. The overlap constraint in \S\ref{sec:design-rationale} must therefore account for both transfer and computation time. Host DRAM also competes with KV caches and other inference data, limiting the capacity available for expert weights.

\noindent\textbf{Portability Across Accelerator Platforms.}
Alcor separates CPU--GPU coordination from accelerator-specific primitives. We developed an initial prototype on NVIDIA hardware and completed the implementation on the non-NVIDIA platform used in our evaluation. A lightweight adapter maps shared-memory visibility, asynchronous transfers, and device-side dependencies to platform-specific mechanisms, while preserving the common handoff protocol.

\noindent\textbf{Applicability and Limitations.}
Alcor is most beneficial when routing exhibits hotspots, expert computation lies on the decode critical path, hotspots drift, and sufficient CPU capacity and GPU overlap are available ($\eta \leq 1$). In our 16-GPU workload, the Top-8 experts receive approximately 31\% of routed tokens, providing substantial offload opportunities.

Its benefits diminish under uniform routing, where little excess hot-expert traffic exists. Prefill is outside its primary target regime: large expert batches are typically compute-bound, limiting CPU offloading benefits. Finally, competing CPU workloads, limited host memory, or insufficient GPU overlap can expose CPU execution on the critical path. Expert-slot and token limits must therefore reflect available resources.

\vspace{-0.1in}

\section{Related Work}
\label{sec:related-work}
\vspace{-0.1in}

\noindent\textbf{GPU-Side Expert Balancing.}
GPU-side approaches address expert imbalance through replica placement and routing. DeepSeek's EPLB replicates hot experts across ranks~\cite{deepseek2024v3,deepseek2025eplb}. HarMoEny reroutes tokens toward GPUs hosting replicas and overlaps expert-weight transfers with computation~\cite{harmoeny}. UltraEP combines microbatch- and layer-level quota planning with rack-scale replica migration~\cite{ultraep}; DETAG adapts hot-expert replica pools and uses load- and topology-aware gating~\cite{detag}. Per request, ELDR predicts decode expert locality from prefill signatures and selects less-loaded workers with better expert matches, without changing expert placement~\cite{eldr}. These systems retain GPU-based expert execution. Alcor complements GPU-side balancing by diverting excess hot-expert branches to CPUs before Dispatch.

\noindent\textbf{CPU--GPU Hybrid Inference.}
Fiddler, CRAFT, and KTransformers use CPU expert computation to support large MoE models on one or a few GPUs~\cite{fiddler2025,craft2026,ktransformers2025}. MoE-Lightning improves batched throughput through a CPU--GPU--I/O pipeline~\cite{moelightning2025}. LIA combines AMX computation with CXL memory expansion~\cite{lia2025}. CoX-MoE maps experts across GPUs and AMX-enabled CPUs, while TriMoE additionally exploits near-memory compute~\cite{coxmoe2026,trimoe2026}. PowerInfer exploits neuron-level activation sparsity in dense models, placing frequently activated neurons on GPUs and less active neurons on CPUs~\cite{powerinfer}. These systems primarily address model capacity or throughput on memory-constrained hardware. Alcor targets dynamic expert-load imbalance in multi-GPU EP clusters. Unlike KTransformers' Expert Deferral, Alcor merges CPU results within the same layer and decode step.

\noindent\textbf{CPU as an Expert-Weight Store.}
MoE-Infinity and related expert-storage designs keep weights in host memory and fetch them to GPUs for execution~\cite{moeinfinity2024,towardmoe2024}. These systems extend GPU memory capacity through host-backed storage, while expert MLPs remain GPU-executed. Alcor also executes selected expert branches on CPUs, reducing GPU work.

\noindent\textbf{CPU Assistance at Other Granularities.}
FastDecode offloads memory-bound attention to CPU nodes while retaining compute-intensive operations on GPUs~\cite{fastdecode2024}. Chorus moves selected long requests to AMX-enabled CPU groups for decode, releasing GPU KV-cache capacity and improving request goodput~\cite{chorus2026}. UEP uses CPU threads to execute EP RDMA operations on behalf of GPUs, while payloads travel through GPUDirect RDMA~\cite{uep2026}. These systems share Alcor's use of host resources but address different bottlenecks and execution granularities: attention, request-level KV-cache capacity, and EP communication. Alcor instead offloads token--expert branches to mitigate expert imbalance while requests remain on the GPU execution path.

\vspace{-0.2in}

\section{Conclusion}
\vspace{-0.15in}

This paper presents Alcor, a CPU-assisted hot-expert offloading system for MoE decoding. Alcor dynamically diverts selected token--expert branches to node-local CPUs before EP Dispatch, reducing GPU computation and communication without changing expert placement or consuming additional HBM. Through several optimization techniques, Alcor improves distributed MoE decoding performance.

\bibliographystyle{plain}
\bibliography{ref}

@inproceedings{shazeer2017outrageously,
  title     = {Outrageously Large Neural Networks:
               The Sparsely-Gated Mixture-of-Experts Layer},
  author    = {Shazeer, Noam and Mirhoseini, Azalia and
               Maziarz, Krzysztof and Davis, Andy and
               Le, Quoc and Hinton, Geoffrey and Dean, Jeff},
  booktitle = {International Conference on Learning Representations (ICLR)},
  year      = {2017},
  url       = {https://arxiv.org/abs/1701.06538}
}

@article{deepseek2024v3,
  author = {{DeepSeek-AI}},
  title  = {{DeepSeek-V3 Technical Report}},
  year   = {2024},
  eprint = {2412.19437},
  archivePrefix = {arXiv},

  journal = {arXiv preprint arXiv:2412.19437},
  primaryClass = {cs.CL},
  url = {https://arxiv.org/abs/2412.19437}
}

@misc{deepseek2025eplb,
  author = {{DeepSeek-AI}},
  title  = {{Expert Parallelism Load Balancer (EPLB)}},
  year   = {2025},
  howpublished = {\url{https://github.com/deepseek-ai/EPLB}},
  note = {Source code repository}
}

@misc{harmoeny,
  author = {Doucet, Z. and Sharma, R. and de Vos, M. and
            Pires, R. and Kermarrec, A.-M. and Balmau, O.},
  title  = {{HarMoEny: Efficient Multi-GPU Inference of MoE Models}},
  year   = {2025},
  eprint = {2506.12417},
  archivePrefix = {arXiv}
}

@misc{ultraep,
  author = {Wei, X. and Jin, C. and Dai, T. and others},
  title  = {{UltraEP: Unleash MoE Training and Inference on Rack-Scale Nodes with Near-Optimal Load Balancing}},
  year   = {2026},
  eprint = {2606.04101},
  archivePrefix = {arXiv}
}

@inproceedings{detag,
  author = {Yang, J. and Tu, H. and Zhao, G. and Xu, H. and Wang, B. and Li, L.},
  title  = {{Dynamic Hot Expert Replication with Load and Topology-Aware Joint Gating for Distributed MoE Inference (DETAG)}},
  booktitle = {IEEE International Conference on Quality of Service (IWQoS)},
  pages  = {1--6},
  year   = {2026},
  doi    = {10.1109/IWQoS70441.2026.11661192}
}

@inproceedings{eldr,
  author = {Choi, S. and Cho, S. and Xiong, Y. and Yang, Z. and Kwon, Y. and Cheng, P.},
  title  = {{ELDR: Expert-Locality-Aware Decode Routing for PD-Disaggregated MoE Serving}},
  booktitle = {USENIX Annual Technical Conference (ATC)},
  pages  = {739--753},
  year   = {2026},
  doi    = {10.1145/3828523.3857077}
}

@inproceedings{fiddler2025,
  author = {Kamahori, K. and Tang, T. and Gu, Y. and Zhu, K. and Kasikci, B.},
  title  = {{Fiddler: CPU-GPU Orchestration for Fast Inference of Mixture-of-Experts Models}},
  booktitle = {International Conference on Learning Representations (ICLR)},
  year   = {2025}
}

@inproceedings{craft2026,
  author = {Wang, W. and Hou, Y. and Ji, Y. and Qu, P. and Zhang, Y.},
  title  = {{Achieving Cloud-Grade SLOs for Local Mixture-of-Experts Inference through CPU-GPU Hybrid Design}},
  booktitle = {USENIX Symposium on Operating Systems Design and Implementation (OSDI)},
  pages  = {1089--1106},
  year   = {2026}
}

@inproceedings{ktransformers2025,
  author = {Chen, H. and Xie, W. and Zhang, B. and others},
  title  = {{KTransformers: Unleashing the Full Potential of CPU/GPU Hybrid Inference for MoE Models}},
  booktitle = {ACM Symposium on Operating Systems Principles (SOSP)},
  pages  = {1014--1029},
  year   = {2025},
  doi    = {10.1145/3731569.3764843}
}

@inproceedings{moelightning2025,
  author = {Cao, S. and Liu, S. and Griggs, T. and Schafhalter, P. and Liu, X. and Sheng, Y. and Gonzalez, J. E. and Zaharia, M. and Stoica, I.},
  title  = {{MoE-Lightning: High-Throughput MoE Inference on Memory-Constrained GPUs}},
  booktitle = {ACM International Conference on Architectural Support for Programming Languages and Operating Systems (ASPLOS)},
  pages  = {715--730},
  year   = {2025},
  doi    = {10.1145/3669940.3707267}
}

@inproceedings{lia2025,
  author = {Kim, H. and Wang, N. and Xia, Q. and Huang, J. and Yazdanbakhsh, A. and Kim, N. S.},
  title  = {{LIA: A Single-GPU LLM Inference Acceleration with Cooperative AMX-Enabled CPU-GPU Computation and CXL Offloading}},
  booktitle = {International Symposium on Computer Architecture (ISCA)},
  pages  = {544--558},
  year   = {2025},
  doi    = {10.1145/3695053.3731092}
}

@inproceedings{coxmoe2026,
  author = {Son, M.-Y. and Chen, Y. and Yoo, S. and Choi, S. and Kim, J.-Y.},
  title  = {{CoX-MoE: Coalesced Expert Execution for High-Throughput MoE Inference with AMX-Enabled CPU-GPU Co-Execution}},
  booktitle = {Design Automation Conference (DAC)},
  pages  = {1--7},
  year   = {2026},
  doi    = {10.1145/3770743.3804296}
}

@inproceedings{trimoe2026,
  author = {Pan, Y. and He, Y. and Han, T. and others},
  title  = {{TriMoE: Augmenting GPU with AMX-Enabled CPU and DIMM-NDP for High-Throughput MoE Inference via Offloading}},
  booktitle = {Design Automation Conference (DAC)},
  pages  = {1--7},
  year   = {2026},
  doi    = {10.1145/3770743.3803959}
}

@inproceedings{powerinfer,
  author = {Song, Y. and Mi, Z. and Xie, H. and Chen, H.},
  title  = {{PowerInfer: Fast Large Language Model Serving with a Consumer-Grade GPU}},
  booktitle = {ACM Symposium on Operating Systems Principles (SOSP)},
  year   = {2024}
}

@misc{moeinfinity2024,
  author = {Xue, L. and Fu, Y. and Lu, Z. and Mai, L. and Marina, M. K.},
  title  = {{MoE-Infinity: Efficient MoE Inference on Personal Machines with Sparsity-Aware Expert Cache}},
  year   = {2024},
  eprint = {2401.14361},
  archivePrefix = {arXiv},

  primaryClass = {cs.LG}
}

@inproceedings{towardmoe2024,
  author = {Huang, H. and Ardalani, N. and Sun, A. and others},
  title  = {{Toward Efficient Inference for Mixture of Experts}},
  booktitle = {Advances in Neural Information Processing Systems (NeurIPS)},
  volume = {37},
  year   = {2024}
}

@misc{fastdecode2024,
  author = {He, J. and Zhai, J.},
  title  = {{FastDecode: High-Throughput GPU-Efficient LLM Serving Using Heterogeneous Pipelines}},
  year   = {2024},
  eprint = {2403.11421},
  archivePrefix = {arXiv},

  primaryClass = {cs.DC}
}

@inproceedings{chorus2026,
  author = {Chen, D. and Zhou, Y. and Yao, S. and others},
  title  = {{Chorus: GPU-CPU Cooperative LLM Serving for Length-Skewed Decode}},
  booktitle = {USENIX Annual Technical Conference (ATC)},
  pages  = {706--722},
  year   = {2026},
  doi    = {10.1145/3828523.3857065}
}

@inproceedings{uep2026,
  author = {Mao, Z. and Zhang, Y. and Cui, C. and others},
  title  = {{UEP: Portable Expert-Parallel Communication}},
  booktitle = {USENIX Symposium on Operating Systems Design and Implementation (OSDI)},
  pages  = {1107--1123},
  year   = {2026}
}

@misc{deepseek2026v4flash,
  author       = {{DeepSeek-AI}},
  title        = {{DeepSeek-V4-Flash Model Card and Configuration}},
  year         = {2026},
  howpublished = {\url{https://huggingface.co/deepseek-ai/DeepSeek-V4-Flash}},

  note = {Hugging Face model card}
}

@inproceedings{lepikhin2021gshard,
  title     = {GShard: Scaling Giant Models with Conditional
               Computation and Automatic Sharding},
  author    = {Lepikhin, Dmitry and Lee, HyoukJoong and
               Xu, Yuanzhong and Chen, Dehao and Firat, Orhan and
               Huang, Yanping and Krikun, Maxim and
               Shazeer, Noam and Chen, Zhifeng},
  booktitle = {International Conference on Learning Representations (ICLR)},
  year      = {2021},
  url       = {https://arxiv.org/abs/2006.16668}
}

@article{fedus2022switch,
  title   = {Switch Transformers: Scaling to Trillion Parameter
             Models with Simple and Efficient Sparsity},
  author  = {Fedus, William and Zoph, Barret and Shazeer, Noam},
  journal = {Journal of Machine Learning Research},
  volume  = {23},
  number  = {120},
  year    = {2022},
  url     = {https://jmlr.org/papers/v23/21-0998.html}
}

@inproceedings{patel2024splitwise,
  title     = {Splitwise: Efficient Generative LLM Inference
               Using Phase Splitting},
  author    = {Patel, Pratyush and Choukse, Esha and
               Zhang, Chaojie and Shah, Aashaka and
               Goiri, Inigo and Maleki, Saeed and
               Bianchini, Ricardo},
  booktitle = {Proceedings of the 51st Annual International
               Symposium on Computer Architecture (ISCA)},
  pages     = {118--132},
  year      = {2024},
  doi       = {10.1109/ISCA59077.2024.00019}
}

@inproceedings{zhong2024distserve,
  title     = {DistServe: Disaggregating Prefill and Decoding
               for Goodput-Optimized Large Language Model Serving},
  author    = {Zhong, Yinmin and Liu, Shengyu and Chen, Junda and
               Hu, Jianbo and Zhu, Yibo and Liu, Xuanzhe and
               Jin, Xin and Zhang, Hao},
  booktitle = {Proceedings of the 18th USENIX Symposium on
               Operating Systems Design and Implementation (OSDI)},
  pages     = {193--210},
  year      = {2024},
  url       = {https://www.usenix.org/conference/osdi24/presentation/zhong-yinmin}
}

@misc{auxiliarylossfree2024,
  author       = {Wang, Lei and Gao, Hu and Zhao, Cheng and Sun, Xu and Dai, Deli},
  title        = {Auxiliary-Loss-Free Load Balancing Strategy for Mixture-of-Experts},
  year         = {2024},
  eprint       = {2408.15664},
  archivePrefix = {arXiv},
  primaryClass = {cs.LG}
}

@misc{yu2025activatedexperts,
  author        = {Yu, Y. and Ma, H. and Agarwal, K. and others},
  title         = {Efficient MoE Serving in the Memory-Bound Regime: Balance Activated Experts, Not Tokens},
  year          = {2025},
  eprint        = {2512.09277},
  archivePrefix = {arXiv},
  primaryClass  = {cs.LG}
}

@misc{vllmascend_eplb,
  author       = {{vLLM-Ascend}},
  title        = {Expert Parallelism Load Balancer (EPLB): Usage Recommendations},
  howpublished = {\url{https://docs.vllm.ai/projects/ascend/en/latest/user_guide/feature_guide/expert_parallelism_load_balancer.html}},
  note         = {Documentation}
}

@misc{intel_amx,
  author       = {{Intel}},
  title        = {{Intel Advanced Matrix Extensions (AMX) Overview}},
  howpublished = {\url{https://www.intel.com/content/www/us/en/products/docs/accelerator-engines/advanced-matrix-extensions/overview.html}},
  note         = {Technical Documentation}
}

@misc{larabel2023amx,
  author       = {Larabel, Michael},
  title        = {{Intel Advanced Matrix Extensions (AMX) Performance with Xeon Scalable Sapphire Rapids}},
  year         = {2023},
  howpublished = {\url{https://www.phoronix.com/review/intel-xeon-amx}},
  note         = {Phoronix}
}

\end{document}